\documentclass[aps,prl,10pt,twocolumn,superscriptaddress,amsmath,amssymb,floatfix]{revtex4-2}
\usepackage{graphicx}
\usepackage{bm}
\usepackage{mathrsfs}
\usepackage{xcolor}
\usepackage[colorlinks=true,linkcolor=blue!40!black,citecolor=blue!40!black,urlcolor=blue!40!black]{hyperref}

\newcommand{\dd}{\mathrm d}
\newcommand{\calO}{\mathcal{O}}
\newcommand{\HH}{\mathrm H}
\IfFileExists{ulem.sty}{\usepackage[normalem]{ulem}}{\def\ulemmissing{}}
\ifdefined\ulemmissing\fi
\definecolor{cvert}{RGB}{25,115,55}
\definecolor{cbleu}{RGB}{25,90,175}
\definecolor{cgris}{RGB}{115,115,115}
\definecolor{corange}{RGB}{185,85,5}
\definecolor{cviolet}{RGB}{125,55,155}
\definecolor{crouge}{RGB}{175,25,40}

\newcommand{\maybefigure}[1]{\IfFileExists{#1}{\includegraphics[width=\columnwidth]{#1}}{%
		\fbox{\parbox[c][3cm][c]{0.9\columnwidth}{\centering\small\color{red}Figure to come:\\ \nolinkurl{#1}}}}}
\usepackage{mathtools,amsthm}
\usepackage{booktabs}
\newcommand{\Var}{\operatorname{Var}}
\newcommand{\norm}[1]{\left\lVert #1\right\rVert}
\newcommand{\probP}{\text{I\kern-0.15em P}}
\newtheorem{proposition}{Proposition}

\begin{document}
	
	\title{Numerical neural network field theory from Schwinger--Dyson identities}
	
	\author{Bastien Duboeuf}
	\affiliation{Max-Planck-Institut f\"ur Gravitationsphysik (Albert-Einstein-Institut), Am M\"uhlenberg 1, 14476 Potsdam, Germany}
	
	\author{Fabian Ruehle}
	\affiliation{Department of Physics \& Mathematics, Northeastern University, Boston, MA 02115, USA}
	\affiliation{NSF Institute for Artificial Intelligence and Fundamental Interactions (IAIFI), Boston, MA, USA}
	
	\date{\today}
	
	\begin{abstract}
		In neural network field theory, a field theory is defined by an ensemble of networks. We construct such ensembles numerically for interacting theories by imposing Schwinger--Dyson identities in field space. In our construction, the networks need not be invertible, and lattice field theory appears as a special case. The same identities can also reveal errors in the trained ensemble without needing an independent simulation. For $\phi^4$ theory in two dimensions, we reproduce Monte Carlo at the percent level in a small box, also near the critical point.
	\end{abstract}
	
	\maketitle
	
	\section{Introduction}
	An ensemble of neural networks defines a probability distribution over functions and hence, through its correlation functions, a field theory. This is the idea behind neural network field theory (NNFT)~\cite{Halverson:2020trp,Demirtas:2023fir,Ferko:2025ogz,Ferko:2026axm,Frank:2025zuk,Halverson:2024axc,Frank:2026bui,Ferko:2026kkm,Hashimoto:2024aga}, see~\cite{Halverson:2026pmb} for a review. Most of the NNFT work is analytic. One fixes a neural network (NN) architecture and a distribution of its parameters, and computes the correlators exactly in the Gaussian-process limit and perturbatively in the inverse width~\cite{Demirtas:2023fir,Halverson:2021aot}. In this letter, we go in the opposite direction. Starting from an interacting action at finite coupling, we construct a distribution of network parameters whose correlators are those of the action. Numerical ensembles have been built before for Liouville theory~\cite{Ferko:2026axm} and for free Maxwell theory~\cite{Ferko:2026mda}, but with constructions specific to each theory. Our construction is general and can be used to test analytic results of NNFT beyond perturbation theory.
	
	The most obvious approach to constructing such an ensemble would be to run Hamiltonian Monte Carlo (HMC)~\cite{Duane:1987de} on the network parameters $\theta$, with the action $S[F_\theta]$ of the network field $F_\theta$ as the potential. However, this samples the wrong distribution, since a flat measure on $\theta$ is not a flat measure on the fields. Instead, for an injective parametrization, the correct measure on $\theta$ is
	\begin{equation}
		\dd\mu(\theta)\propto e^{-S[F_\theta]}\sqrt{\det G(\theta)}\,\dd\theta\,,\quad
		G_{ij}=\!\int\!\dd^dx\,\partial_{i}F_\theta\,\partial_{j}F_\theta\,,
		\label{eq:metric}
	\end{equation}
	with $\partial_i=\partial/\partial\theta_i$. Thus, HMC with the action alone misses the factor $\sqrt{\det G}$. Moreover, expressive networks have more parameters than the field has degrees of freedom. Then $G$ is singular, and the measure along the fibers of the parametrization has to be specified separately~\cite{evans1991measure,diaconis2013sampling}. Normalizing flows~\cite{Albergo:2019eim} avoid this problem but require invertible maps, while diffusion models~\cite{Tomiya:2026tbc,Grinwald:2026phx} and stochastic path samplers~\cite{Chen:2026bqw} generate lattice configurations rather than network parameters.
	
	We show that both problems of HMC disappear if one imposes the Schwinger--Dyson (SD) identities of the target theory in field space. These identities do not involve the metric or a density, so neither the architecture nor the generator needs to be invertible. In exchange, the resulting ensemble is only approximate. The SD identities also ``self-diagnose'' the trained NN ensemble without needing an independent simulation. However, this check is one-sided. It can prove that an ensemble is wrong, but not that it is right. Note also that SD relations have previously been used as a loss for the inverse problem, namely to learn the couplings of a lattice action from samples~\cite{Shukla:2025awk}. Here, we use them to construct the ensemble from the action.
	
	\section{Schwinger--Dyson identities}
\begin{figure}[t]
		\includegraphics[width=\columnwidth]{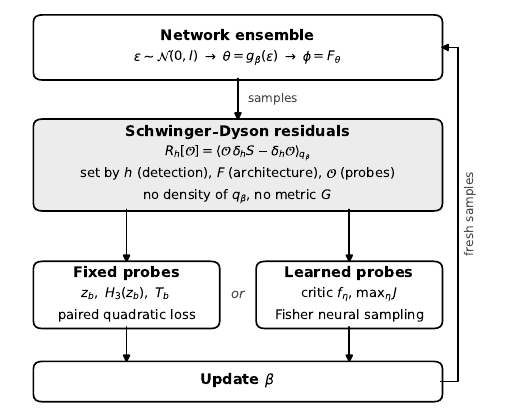}
		\caption{The Schwinger--Dyson construction. The residuals~\eqref{eq:sdh}, which depend on the choice of $(h,F,\calO)$, serve as the training objective for $\beta$. Neither a density nor a metric enters.}
		\label{fig:concept}
	\end{figure}

	The SD identities follow from the invariance of the functional integral under a shift $\phi\to\phi+\varepsilon h$ of the integration variable, whose Jacobian is one. For any regular functional $\calO$ and any detection function $h$, the identity
	\begin{equation}
		R_h[\calO]\equiv\big\langle\calO\,\delta_hS-\delta_h\calO\big\rangle=0
		\label{eq:sdh}
	\end{equation}
	holds exactly under the target measure, where $\delta_h\calO=\frac{\dd}{\dd t}\calO[\phi+th]\big|_{t=0}$ is the change of $\calO$ along $h$. We consider a trial ensemble $q_\beta$ of networks whose parameters $\theta=g_\beta(\epsilon)$ are the output of a generator network $g_\beta$ with trainable weights $\beta$, applied to Gaussian latent variables $\epsilon$. The residuals, estimated from samples of the ensemble, are differentiable in $\beta$. Training only needs the action, its derivatives, and the probes. It needs neither the density of the ensemble nor the metric of the parametrization (Fig.~\ref{fig:concept}). Unlike the parameter-space identities of Ref.~\cite{Ferko:2026kkm}, ours involve neither the score of the parameter distribution nor the Jacobian of a parameter displacement, so $g_\beta$ can be an ordinary multilayer perceptron.
	
	\subsection{The triple \texorpdfstring{$(\mathscr H,\mathscr F,\mathscr O)$}{(H, F, O)}}
	Equation~\eqref{eq:sdh} involves three independent choices. The \emph{detection functions} $h\in\mathscr H$ specify the directions along which the SD equation is imposed. The \emph{architecture} $F$ determines the set $\mathscr F=\{F_\theta\}$ of fields that the networks can reach. The \emph{probes} $\calO\in\mathscr O$ select which correlators are tested. Training imposes exactly the constraints~\eqref{eq:sdh} with $(h,\calO)\in\mathscr H\times\mathscr O$, so this triple determines which regulated theory we compute. When all reachable fields lie in a finite-dimensional space and we impose a complete set of identities on it, these identities determine a measure on that space, that is, a regulated version of the theory~\cite{SM}.
	
	Lattice field theory is the special case in which both $\mathscr H$ and $\mathscr F$ are spanned by functions localized on the lattice sites. Then the metric~\eqref{eq:metric} is trivial, and HMC is exact. In \cite{Jejjala:2026ejp}, the authors sample the lattice case with HMC in parameter space and show that any exact invertible linear readout of the interacting theory needs dependent amplitudes. A nonlinear, overparametrized architecture whose output is mapped into the regulated space also approximates a regulated measure, so the no-go theorems of Refs.~\cite{Harvey:2026iqd,Ferko:2026luj} do not apply.
	
	\subsection{Selecting the SD identities to impose}
	We denote the regulated space by $\mathscr F_\Lambda$ and choose an orthonormal basis $e_a$, with 
	\begin{equation}
		\langle e_a,e_b\rangle\equiv\int\dd^dx\,e_ae_b=\delta_{ab}\,,
		\quad a=0,\dots,\mathcal D-1\,.    
	\end{equation}
	A field in $\mathscr F_\Lambda$ has coordinates $c_a$, and the target measure is $\dd\mu_\Lambda\propto e^{-S_\Lambda(c)}\dd^{\mathcal D}c$. For $\mathscr H=\{e_a\}$, \eqref{eq:sdh} becomes $R_a[\calO]=\langle D_a\calO-\partial_{c_a}\calO\rangle=0$, where $D_a=\partial S_\Lambda/\partial c_a$. We work with whitened coordinates $z_a=c_a/\sigma_a$, which are independent standard normal variables under the self-consistent Gaussian (Hartree) ensemble. We compare two ways of choosing the probes.
	
	\smallskip\noindent\textbf{Fixed probes.~} We choose a finite family of probes in advance, namely the coordinates $z_b$, their Hermite cubics $H_3(z_b)$, and the vertex projections $\int e_b\phi^3$. Together with the $\mathcal D$ directions $e_a$, this gives $3\mathcal D^2$ identities. Note that if we only used linear probes, the Hartree ensemble would solve all of the identities, and we would not be sensitive to non-Gaussian fluctuations~\cite{SM}. In training, we minimize the sum of the squared residuals of these identities, each estimated from two independent batches.
	
	\smallskip\noindent\textbf{Learned probes.~} Instead of fixing the probes, we let a second network, the critic $f_\eta(z)\in\mathbb R^{\mathcal D}$ with parameters $\eta$, provide one probe for each direction $e_a$. The identities then enter through
	\begin{equation}
		\min_\beta\max_\eta J,\quad J=\Big\langle\sum_a\big(\partial_{z_a}f_a-D^z_af_a\big)-\gamma|f|^2\Big\rangle_{q_\beta},
		\label{eq:J}
	\end{equation}
	where $D^z_a=\sigma_aD_a$ and $\gamma$ sets the strength of the penalty. The critic looks for the combination of identities that the ensemble violates most, the penalty keeps the critic finite, and the generator then removes the violation that the critic has found.
	
	For the optimal critic, $4\gamma J=\langle|s_p-s_q|^2\rangle_{q_\beta}$ is the Fisher divergence~\cite{hyvarinen2005estimation,lyu2009interpretation} between the score $s_p=-\nabla_zS$ of the target and the score $s_q$ of the ensemble. It vanishes only if the two scores agree, and any critic that is not optimal gives a lower bound. This method is known as Fisher neural sampling (FNS)~\cite{hu2018stein}, and it is based on the relation between SD identities and Stein or Fisher discrepancies~\cite{liu2016kernelized,gorham2017measuring,Joseph:2026hom}. Note that the score $s_q$ of the ensemble is never evaluated. After an integration by parts, the divergence of the critic takes its place, and the critic learns $s_q$ implicitly through $f=(s_p-s_q)/2\gamma$.
	
	\section{Benchmark}
	We consider the action 
	\begin{equation}
		\label{eq:Phi4}
		S=\int\dd^2x\,[\frac12(\partial\phi)^2+\frac12m^2\phi^2+\lambda\phi^4]
	\end{equation}
	on a periodic box of side length $L$, with $\lambda=0.5$. We keep the real Fourier modes with $|k_\mu|\leq\Lambda=\pi$, which gives $\mathcal D=49$ for $L=6$, and we integrate the quartic term exactly~\cite{SM}. As a reference, we run HMC on the Fourier coefficients~\cite{SM}.
	
	\subsection{Cos-net}
	The Cos-net is the NN architecture $\phi=\sum_ia_i\cos(w_i\cdot x+b_i)$. We fix its frequencies to the momenta of the box, with one neuron for each pair $\pm k$ of retained momenta, which gives $24$ neurons and a constant. We parametrize each neuron by its cosine and sine coefficients. These agree with the $c_a$ up to a fixed rotation~\cite{SM}, so the metric~\eqref{eq:metric} is trivial.
	
	\subsection{Projected SIREN} Our second architecture is a sinusoidal representation network (SIREN)~\cite{sitzmann2020implicit} $\psi_\omega$ with two hidden layers. Its weights $\omega$ are the output of a hypernetwork, that is, a NN whose outputs are the weights of another NN. We project the output of the SIREN onto the retained modes,
	\begin{align}
		\psi_\omega(x)&=a\cdot\sin\!\big(W_2\sin(\omega_0(W_1\gamma(x)+b_1))+b_2\big)+b_3,\nonumber\\
		c_a&=\langle e_a,\psi_\omega\rangle,
		\label{eq:siren}
	\end{align}
	where $\gamma(x)$ is a periodic embedding~\cite{SM} that makes $\psi_\omega$ periodic for any weights. With $369$ weights for $49$ modes, the metric of the SIREN is singular, and naive HMC fails~\cite{SM}. For both architectures, we multiply each configuration by a random global sign to enforce the $\mathbb Z_2$ symmetry. Details of both generators are given in the Supplemental Material~\cite{SM}.
	
	Every layer of the hypernetwork must be at least as wide as $\mathcal D$. Otherwise $\mathrm{rank}(\partial c/\partial\epsilon)<\mathcal D$, so the generated distribution lives on a submanifold and has no density. The rank is cheap to compute, and all our generators at $L=6$ have full rank. This is not a problem for the Cos-net generator, since it adds the latent variables directly to its output, so its rank does not depend on the width of its layers.
	
	\begin{table*}
		\caption{Observables near the critical point ($L=6$, $m^2=-1.9$), averaged over five runs per method (four for the fixed probes). The errors are the standard deviation between the $n$ runs divided by $\sqrt n$, and the brackets give the distance to HMC in units of the combined error.}
		\label{tab:obs}
		\begin{ruledtabular}
			\begin{tabular}{lccccc}
				& Hartree & HMC & Fixed probes & FNS, Cos-net & FNS, projected SIREN\\
				\colrule
				$\chi_2$ & $3.834$ & $11.163(7)$ & $10.918(51)$ $[4.8]$ & $11.364(9)$ $[18]$ & $11.179(12)$ $[1.2]$\\
				$U_{4,0}$ & $0$ & $0.5027(2)$ & $0.3758(48)$ $[27]$ & $0.5109(5)$ $[14]$ & $0.5039(3)$ $[3.0]$\\
				$U_4^{\rm loc}$ & $0$ & $0.3113(1)$ & $0.2842(2)$ $[103]$ & $0.3104(2)$ $[4.5]$ & $0.3115(2)$ $[0.8]$\\
				$V^{-1}\!\int\!\langle\phi^2\rangle$ & $0.3601$ & $0.5416(1)$ & $0.5240(7)$ $[25]$ & $0.5429(2)$ $[6]$ & $0.5408(3)$ $[2.7]$\\
			\end{tabular}
		\end{ruledtabular}
	\end{table*}
	
	\section{Results}
	We compare three constructions, namely fixed probes with the Cos-net, and learned probes with either the Cos-net or the SIREN. We also show results for extended fixed probes, which add further families of probes to the loss~\cite{SM}. For each generator, we report the weight average, that is, an exponential moving average of its weights during training.
	
	\subsection{Symmetric regime}\label{sec:symmetric}
	We compare four observables of~\eqref{eq:Phi4}, namely the susceptibility $\chi_2=\langle c_0^2\rangle$, the Binder cumulant of the zero mode $U_{4,0}=1-\langle c_0^4\rangle/3\langle c_0^2\rangle^2$, the local cumulant $U_4^{\rm loc}=V^{-1}\!\int[1-\langle\phi^4\rangle/3\langle\phi^2\rangle^2]$, which vanishes for any Gaussian ensemble, and the density $V^{-1}\!\int\langle\phi^2\rangle$. At $m^2=1$ the theory is almost Gaussian. There, with learned probes, both architectures reproduce $\chi_2$ and the density to $0.1\%$, while the fixed probes miss the non-Gaussian fluctuations~\cite{SM}. One of six SIREN runs diverged, but the self-diagnosis of Sec.~\ref{sec:diagnosis} catches this, so that we can simply discard every run that fails.
	
	\subsection{Near the critical point}\label{sec:critical}
	For $m^2<0$, the zero mode of~\eqref{eq:Phi4} develops a double well. HMC locates the transition near $m^{2}\simeq-1.9$~\cite{SM}. At this point, the distribution of the magnetization $m=c_0/\sqrt V$ is bimodal, with $U_{4,0}\simeq0.5$ and $U_4^{\rm loc}\simeq0.31$. The latter is six times larger than at $m^2=1$. 
	
\begin{figure}[t]
		\maybefigure{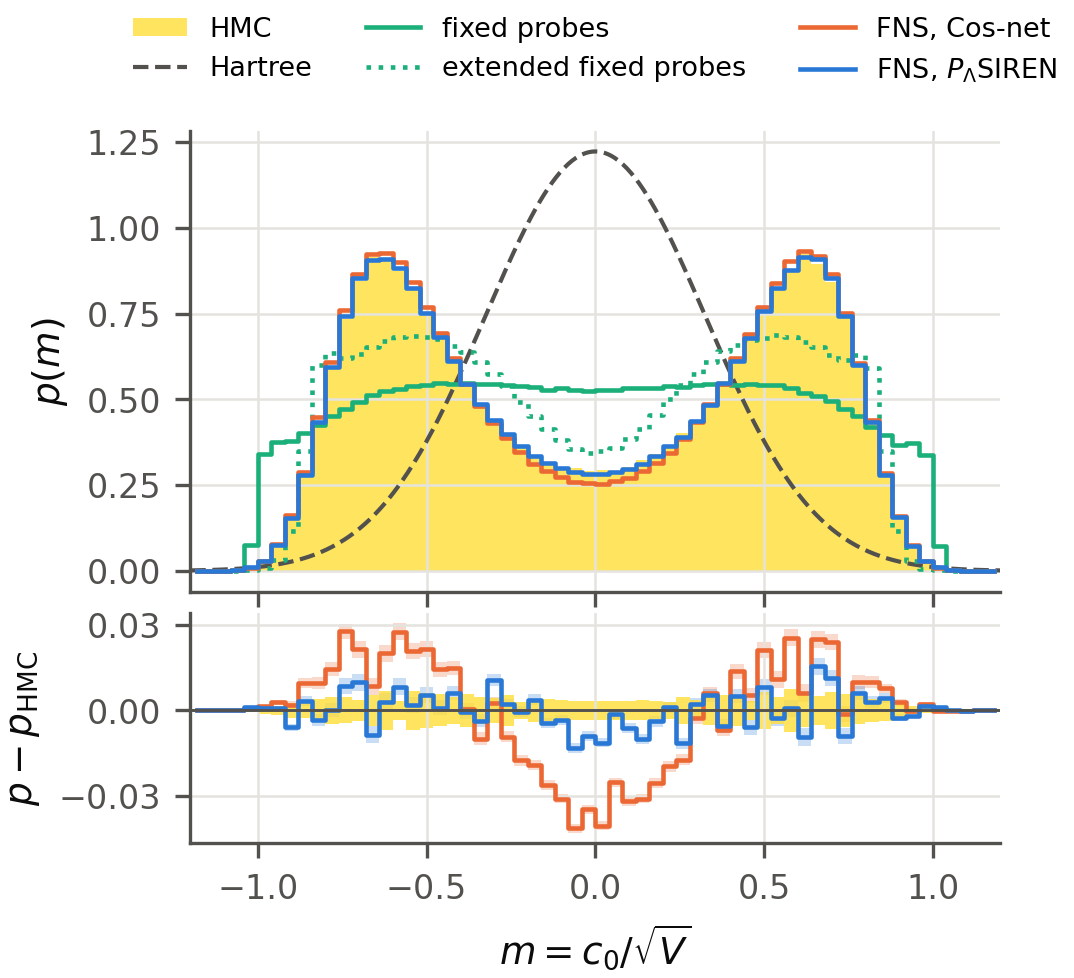}
		\caption{Distribution of the magnetization $m=c_0/\sqrt V$ near the critical point ($m^2=-1.9$, $L=6$). Top: HMC (filled), Hartree (dashed), fixed probes (solid), extended fixed probes (dotted), and the two FNS ensembles. Bottom: difference from HMC for the two FNS ensembles. The bands show the sampling errors, with the error of HMC in yellow. The fixed probes lie outside the plotted range.}
		\label{fig:critical}
	\end{figure}

	The extent to which the Hartree ensemble and our three constructions reproduce these values in this strongly non-Gaussian regime varies widely, see Table~\ref{tab:obs} and Fig.~\ref{fig:critical}. Since the Hartree ensemble is Gaussian, it fails and gives $U_{4,0}=U_4^{\rm loc}=0$. The fixed probes also miss the double well. Their distribution of $m$ has a flat top, and $U_{4,0}$ is $25\%$ too low. The Cos-net reproduces the double well and gets $U_4^{\rm loc}$ right to $0.3\%$. However, its distribution of $m$ has slightly too much weight in the peaks and too little near $m=0$, which makes $\chi_2$ and $U_{4,0}$ about $2\%$ too high in all five runs. The SIREN reproduces all four observables to within $0.06\%$ to $0.24\%$~\cite{SM}. 
	
	\subsection{Self-diagnosis without reference quantities}\label{sec:diagnosis}
	Since the identities hold for every pair $(h,\calO)$, they can also be used to assess an ensemble when there is no reference to compare with. To this end, we train a new critic against a fixed generator NN. The resulting $J$ in~\eqref{eq:J} serves as a lower bound on the Fisher divergence, and we compare it to its value $J^*$ for the Hartree ensemble, which is where the training starts. Note that a large $J$ proves that the ensemble deviates from the target. A small $J$, however, does not prove that the ensemble is correct, and it does not bound the error on any given observable, see Sec.~\ref{sec:largeL}.
	
	For $J$ to be meaningful, three conditions have to hold. Importantly, none of them requires a comparison with Monte Carlo. First, the map from the latent variables $\epsilon$ to the coordinates $c$ must have full rank, $\mathrm{rank}(\partial c/\partial\epsilon)=\mathcal D$. Otherwise the generated fields lie on a lower-dimensional surface and have no density. Their Fisher divergence is then infinite, but a critic with finitely many parameters can still return a small $J$ (Sec.~\ref{sec:largeL}). Second, the critic must be strong enough. When we train it on samples of the Hartree ensemble, for which $J^*$ is known, it has to reach at least $95\%$ of $J^*$. Third, training starts from the Hartree ensemble, so the critic has to give $J/J^*\simeq1$ for the untrained generator~\cite{SM}.
	
\begin{figure}[t]
		\maybefigure{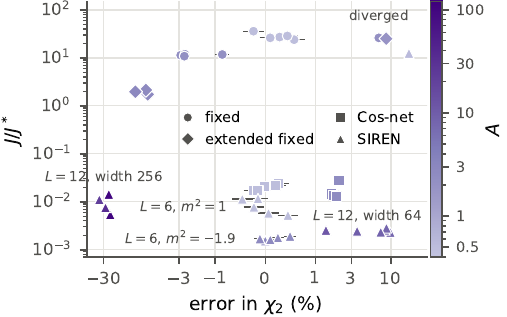}
		\caption{Ratio $J/J^*$ against the error in $\chi_2$, with one point per generator, at $L=6$ ($m^2=1$ and $-1.9$) and $L=12$ ($m^2=-1.9$). The color shows the amplification factor $A$ of~\eqref{eq:A}. The horizontal axis is logarithmic beyond $\pm1\%$. Hollow markers indicate failures that are visible without HMC, namely a divergence or a limit cycle during training. At $L=12$, the width-$256$ generators trained with $n_c=5$ are shown both as weight averages and as live generators (Table~\ref{tab:L12}).}
		\label{fig:summary}
	\end{figure}

	We compute $J$ in the same way for all generators, see Fig.~\ref{fig:summary}. In both regimes ($m^2=1$ and $m^2=-1.9$), the constructions with smaller $J$ are also closer to HMC. Note that $J$ measures how far an ensemble is from the target as a whole, and does not tell us the error on any particular observable~\cite{SM}. Moreover, it is only a lower bound. In addition to $J$, we evaluate $216$ explicit SD identities to see where the trained ensembles deviate from the target. For the Cos-net, for instance, the largest deviations are in the tails of the distribution of $\phi$ at a single point~\cite{SM}.
	
	\subsection{A larger box near the critical point}\label{sec:largeL}
	In a larger box with $L=12$, leading to $\mathcal D=169$ at the same cutoff, the magnetization at $m^2=-1.9$ is more sharply bimodal, with $U_{4,0}=0.519$. We use the SIREN on a $25^2$ quadrature grid, the same training procedure as at $L=6$, and a wider critic, which recovers $97.4\%$ of $J^*$ on the Hartree ensemble~\cite{SM}.
	
	To illustrate why the rank condition of Sec.~\ref{sec:diagnosis} is needed, we first use the hypernetwork of $L=6$, whose layers have width $64<\mathcal D$. The rank of the generators is only $62$ to $64$. All six ensembles overestimate $\chi_2$ by $1.4\%$ to $9.8\%$, but the diagnosis gives $J/J^*\sim2.5\times10^{-3}$, as small as at $L=6$.
	
	With width $256$, the generator has full rank. However, after around $10^4$ updates, the critic and the generator enter a limit cycle, which is visible in the training curves~\cite{SM}. The weight average then averages over the cycle and underestimates $\chi_2$ by $25\%$ to $34\%$. The generator at the end of training, which we call the \emph{live} generator, is $4\%$ to $21\%$ too low, with $J/J^*\leq1.3\times10^{-3}$. We denote the number of critic updates per generator update by $n_c$, which is $5$ in these runs. With $n_c=15$, no cycle appears in either of two runs. They end at $-4.5\%$ and $+3.1\%$ in $\chi_2$, again with values of $J/J^*$ as small as at $L=6$.
	
	In all these ensembles, the error comes from the relative weight of the center and the wells of the zero-mode distribution. For width $64$, we checked that the other modes are nearly correct within bins of $|c_0|$, so the error lies in the weights of the bins, as measured by $P_0$ in Table~\ref{tab:L12}~\cite{SM}. This error is amplified as follows. The field $\phi_\perp$ without its zero mode fluctuates more strongly near $m=0$, so a wrong balance between the center and the wells changes $\langle\phi_\perp^2\rangle$. The zero mode in turn sees the quadratic coefficient $\frac12m^2+6\lambda\langle\phi_\perp^2\rangle$, whose two terms nearly cancel near criticality. At $L=12$, they are $-0.95$ and $+0.88$. The relative sensitivity of this coefficient to $\langle\phi_\perp^2\rangle$,
	\begin{equation}
		A=\frac{6\lambda\langle\phi_\perp^2\rangle}{\big|\frac12m^2+6\lambda\langle\phi_\perp^2\rangle\big|}\,,
		\label{eq:A}
	\end{equation}
	is a mean-field measure of the amplification. We compute it from $\chi_2$ and the density of the generator itself, so it does not require HMC. It grows from $2.7$ at $L=6$ to between $8$ and $17$ for the stable generators at $L=12$, close to the HMC value of $12.7$~\cite{SM}. While $A$ does not bound the error in $\chi_2$, it signals in advance when a small residual no longer guarantees accurate zero-mode observables. A similar gap between a global diagnostic and infrared observables was found for diffusion samplers near criticality~\cite{IsoWang:2026}.
	
	Such a misweighting costs very little in the Fisher divergence. To quantify this, we reweight the HMC ensemble by $e^{\alpha\int\phi_\perp^2}$ and choose $\alpha$ such that the reweighted $\chi_2$ is $5\%$ off. At $L=6$, this costs $J/J^*\simeq1.0\times10^{-3}$. This is already below the values of $J/J^*$ for our accurate generators, which are around $1.7\times10^{-3}$, so their accuracy rests on the comparison with HMC. At $L=12$, the same error costs only $1.3\times10^{-4}$, which is eight times less. The Kullback--Leibler divergence of the reweighted ensemble is small as well~\cite{SM}. With $\alpha$ fitted to $P_0$ instead, the same reweighting reproduces the errors of the width-$64$ generators~\cite{SM}.
	
	Extending this set to $679$ identities at $L=12$, we detect the two live generators that are $18\%$ and $21\%$ off. For errors of a few percent, however, the residuals are no larger than for the accurate generators at $L=6$. Only their pattern differs, with the largest residuals in the lowest nonzero momentum shells~\cite{SM}. Errors of a few percent in $\chi_2$ therefore escape both $J$ and the explicit identities, and only $A$ warns us that they can occur.
	
	\begin{table}[t]
		\caption{Projected SIREN at $L=12$ and $m^2=-1.9$ on the $25^2$ grid, with ranges over runs. The unlabeled rows refer to the weight averages, the rows labeled ``live'' to the generators at the end of training. The parameter $n_c$ is the number of critic updates per generator update, and all width-$64$ runs use $n_c=5$. $P_0$ is the weight of the quarter of HMC configurations with the smallest $|m|$.}
		\label{tab:L12}
		\footnotesize
		\begin{ruledtabular}
			\begin{tabular}{lcccc}
				& & & \multicolumn{2}{c}{width $256$}\\
				& HMC & width $64$ (6) & $n_c=5$ (4) & $n_c=15$ (2)\\
				\colrule
				$\chi_2$, error (\%) & $34.13$ & $+1.4$ to $+9.8$ & $-25$ to $-34$ & $-4.5$, $+3.1$\\
				\quad live & & $+2.8$ to $+8.9$ & $-3.6$ to $-21$ & $-4.6$, $+4.8$\\
				$P_0$ & $0.25$ & $0.19$ to $0.25$ & $0.39$ to $0.46$ & $0.29$, $0.23$\\
				$10^3\,J/J^*$ & & $2.3$ to $2.8$ & $5.4$ to $14$ & $1.4$, $1.7$\\
				\quad live & & $2.1$ to $2.4$ & $0.7$ to $1.3$ & $1.2$, $1.5$\\
				$A$ & $12.7$ & $7.9$ to $11.1$ & $21$ to $104$ & $17$, $10$\\
			\end{tabular}
		\end{ruledtabular}
	\end{table}

	\section{Conclusion}
	By imposing Schwinger--Dyson identities in field space, NNFT becomes a numerical method for interacting theories. The same identities provide a self-diagnosis tool which, however, only works in one direction. If the generator has full rank and the critic is strong enough, a significant $J$ proves a deviation, while a small $J$ does not bound the error on an observable. We illustrated this near the critical point of the 2D $\phi^4$ model in a larger box. There, a small misweighting of the center and the wells of the zero mode costs very little in the Fisher divergence, but it changes $\chi_2$ by several percent. Neither $J$ nor the explicit identities detect errors of this size, but the amplification factor $A$ signals in advance that they can occur. At present, training is also more expensive than Fourier-accelerated HMC. However, generators conditioned on the couplings could amortize this cost when scanning the whole phase diagram.
	
	\begin{acknowledgments}
		We thank J. Halverson, C. Jorge, A. Kleinschmidt and M. Cesaro for useful discussions. The work of BD is supported by a Humboldt Research Fellowship of the Alexander von Humboldt Foundation, and BD thanks the Max Planck Institute for Gravitational Physics (Albert Einstein Institute) for hospitality. The work of FR is supported by NSF grants PHY-2609835 and PHY-2019786 (The NSF AI Institute for Artificial Intelligence and Fundamental Interactions). Computations were performed on the Raven cluster of the Max Planck Computing and Data Facility and on Northeastern's Explorer cluster.
		\textit{Use of AI tools.} Both authors used Claude Opus~5.5 (Anthropic), almost exclusively through Claude Code, to write and debug the training, sampling and analysis code, to run, monitor and organize the numerical experiments, and to draft and edit the text. The authors reviewed all code, outputs and text, and take full responsibility for the content.
	\end{acknowledgments}
	
	\section*{Data availability}
	The code used to train the generators and critics, run the self-diagnosis, and produce the figures and tables is available at \url{https://github.com/BastD/NNFT_moment_matching}. The data shown in the figures and tables are included in the repository. All other data can be regenerated with the code.
	
	\bibliography{references,prl_extra}

\clearpage
\onecolumngrid
\setcounter{equation}{0}\setcounter{figure}{0}\setcounter{table}{0}\setcounter{section}{0}
\renewcommand{\theequation}{S\arabic{equation}}
\renewcommand{\thefigure}{S\arabic{figure}}
\renewcommand{\thetable}{S\arabic{table}}
\renewcommand{\thesection}{S\arabic{section}}
\renewcommand{\thesubsection}{\thesection.\arabic{subsection}}
\makeatletter\renewcommand{\p@subsection}{}\makeatother
\begin{center}
	{\large\bfseries Supplemental Material for\\ ``Numerical neural network field theory from Schwinger--Dyson identities''}\\[0.8em]
	Bastien Duboeuf and Fabian Ruehle
\end{center}
\vspace{1em}
	
	In Section~\ref{sec:theory}, we define the regulated $\phi^4$ theory and its Hartree approximation, describe the HMC simulations that serve as a reference, and locate the critical point. Section~\ref{sec:networks} introduces the network ensembles, explains why HMC in the network parameters fails, and describes the two architectures and their generators. In Section~\ref{sec:identities}, we derive the Schwinger--Dyson identities and the probes that we build from them. Section~\ref{sec:training} describes how we train the generators and shows the training histories at $L=6$, and Section~\ref{Ssec:diagnosis} explains how we diagnose a trained ensemble without a reference. We present the results at $L=6$ in Section~\ref{sec:results} and at $L=12$ in Section~\ref{sec:L12}, and we compare the computational costs in Section~\ref{sec:cost}.
	
	\section{The regulated theory and its reference}
	\label{sec:theory}
	
	\subsection{\texorpdfstring{$\phi^4$ theory on a periodic box}{phi4 theory on a periodic box}}\label{sec:phi4}
	We consider the two-dimensional action
	\begin{equation}
		S=\int\dd^2x\,\left(\tfrac12\partial_\mu\phi\,\partial_\mu\phi+\tfrac12m^2\phi^2+\lambda\phi^4\right)
		\label{eq:phi4}
	\end{equation}
	on the periodic box $\Omega=[0,L]^2$, with $\lambda=0.5$ and $V=L^2$.
	
	\emph{Regulated field space.} We expand the fields in a truncated real Fourier basis. In each direction, the basis functions are
	\begin{equation}
		u_0(t)=L^{-1/2},\quad u_{2j-1}(t)=\sqrt{2/L}\cos(2\pi jt/L),\quad u_{2j}(t)=\sqrt{2/L}\sin(2\pi jt/L),\quad 1\leq j\leq N,
		\label{eq:realbasis}
	\end{equation}
	and for $a=(i_1,i_2)$ we set $e_a(x)=u_{i_1}(x_1)u_{i_2}(x_2)$, with $k_a^2=(2\pi/L)^2[j(i_1)^2+j(i_2)^2]$, $j(0)=0$ and $j(i)=\lceil i/2\rceil$. The cutoff, $|k_\mu|\leq\Lambda=2\pi N/L$, is square, and the regulated space $\mathscr F_\Lambda=\mathrm{span}\{e_a\}$ has dimension $\mathcal{D}=(2N+1)^2$. The basis is orthonormal, $\int_\Omega e_ae_b=\delta_{ab}$. We keep $\Lambda=\pi$ throughout, which gives $\mathcal D=49$ for $(L,N)=(6,3)$ and $\mathcal D=169$ for $(12,6)$. In terms of the coefficients $c_a$, the field, the action, and its derivatives are
	\begin{equation}
		\phi_c(x)=\sum_{a=0}^{\mathcal{D}-1}c_a\,e_a(x),\qquad
		S_N(c)=\frac12\sum_{a}(k_a^2+m^2)c_a^2+\lambda\int_\Omega\dd^2x\,\phi_c^4,
		\qquad D_a\equiv\frac{\partial S_N}{\partial c_a}=(k_a^2+m^2)c_a+4\lambda T_a ,
		\label{eq:action}
	\end{equation}
	where $T_a=\int_\Omega e_a\phi_c^3$. The index $a=0$ labels the constant mode, and the magnetization is $m=c_0/\sqrt V$.
	
	\emph{Target measure.} We define the regulated theory as the probability measure
	\begin{equation}
		\dd\mu_\Lambda(c)=Z_\Lambda^{-1}e^{-S_N(c)}\,\dd^{\mathcal D}c .
		\label{eq:target}
	\end{equation}
	Since the basis is orthonormal, $\dd^{\mathcal D}c$ is the volume element that the $L^2$ inner product induces on $\mathscr F_\Lambda$. In another basis, it would change by a constant factor, which drops out after normalization. Note that the regulator $\mathscr F_\Lambda$, the boundary conditions, and this choice of volume element are all part of the definition of the theory.
	
	\emph{Exact integration of the quartic term.} We evaluate the field on a grid of $4N+1$ points per direction, that is, $13\times13$ at $L=6$ and $25\times25$ at $L=12$. The integrands $\phi_c^4$ and $e_a\phi_c^3$ contain wave numbers up to $4N$ in each component, which this grid resolves without aliasing. Hence, the quadrature gives the action and the projections $T_a$ exactly, up to floating-point errors. We obtain the derivatives $D_a$ by automatic differentiation. To check the implementation, we also compute $T_a$ directly, by projecting $\phi_c^3$ onto $e_a$, and compare it with $[D_a-(k_a^2+m^2)c_a]/4\lambda$.
	
	\emph{Observables.} We compare the susceptibility $\chi_2=\langle c_0^2\rangle$, the Binder cumulant of the zero mode $U_{4,0}=1-\langle c_0^4\rangle/3\langle c_0^2\rangle^2$, the local cumulant $U_4^{\rm loc}=V^{-1}\!\int\dd^2x\,[1-\langle\phi^4\rangle/3\langle\phi^2\rangle^2]$, which vanishes for any Gaussian ensemble, and the density $V^{-1}\!\int\langle\phi^2\rangle$.
	
	\subsection{The Hartree ensemble}\label{sec:hartree}
	For $\lambda\geq0$, the self-consistent Hartree approximation is the centered Gaussian ensemble with independent modes,
	\begin{equation}
		\sigma_a^2=\langle c_a^2\rangle_\HH=\frac1{k_a^2+M_\HH^2},\qquad M_\HH^2=m^2+12\lambda v_\HH,\qquad v_\HH=\frac1V\sum_a\sigma_a^2 .
		\label{eq:hartree}
	\end{equation}
	It includes the self-consistent tadpole correction to the mass, but no connected higher cumulants, so $U_{4,0}=U_4^{\rm loc}=0$. In a finite box, the gap equation has a unique positive root for every $m^2$, because the zero mode contributes the term $1/(VM_\HH^2)$ to $v_\HH$. We solve it by iteration for $m^2>0$ and by bisection for $m^2\le0$. At $L=6$, the solution gives $\chi_2=0.48522$ and a density of $0.17682$ at $m^2=1$, and $M_\HH^2=0.2608$, $\chi_2=\sigma_0^2=3.834$, and a density of $0.3601$ at $m^2=-1.9$.
	
	The Hartree ensemble can be sampled exactly, and we use it in three ways. First, its widths define the whitened coordinates
	\begin{equation}
		z_a=c_a/\sigma_a,\qquad D_a^z=\sigma_aD_a ,
		\label{eq:whitening}
	\end{equation}
	in which we write all probes. Second, all generators start from it. Third, since its score is known, we use it to normalize the objective of the learned probes.
	
	\subsection{HMC reference}\label{sec:hmc}
	We generate the reference ensembles by HMC directly in the coefficients $c_a$, with the same action and quadrature as in training, so they sample the target~\eqref{eq:target} exactly.
	
	\emph{Symmetric regime, $m^2=1$.} For each trajectory, we draw Gaussian momenta with a unit mass matrix, integrate Hamilton's equations with $8$ leapfrog steps of size $0.15$, and accept or reject the result with a Metropolis test. The acceptance rate is $84.5\%$. We compared the pairs (step size, number of steps) $(0.06,20)$, $(0.10,12)$ and $(0.15,8)$, which have the same trajectory length, and chose the one that minimizes the product $n_{\rm lf}\,\tau_{\rm int}$ of the number of leapfrog steps and the integrated autocorrelation time. We run ten independent chains, each with $3000$ thermalization trajectories followed by $10^6$ recorded trajectories. We estimate the errors with a jackknife over $50$ blocks of $20\,000$ trajectories, which accounts for the correlation between the moments in each ratio. The integrated autocorrelation times are $1.4$ trajectories for $c_0^2$ and $13$ for the density. The jackknife errors agree with the spread between chains, with $\chi^2/{\rm dof}$ between $0.5$ and $1.4$ for the four observables. We combine the chains with inverse-variance weights. A chain takes about $2.5$\,h on one CPU core (Intel Xeon E7-8867 v4, 2.40\,GHz).
	
	\emph{Near the critical point.} For $m^2<0$, we use a second implementation, which differs from the first in four ways. First, it uses Fourier acceleration, with momenta $\pi_a\sim\mathcal N(0,M_a)$, $M_a=k_a^2+\mu^2$ and $\mu^2=\max(M_{\rm H}^2,0.25)$, so that all modes oscillate with the same frequency. Second, the length of each trajectory is drawn from $[0.9,1.1]\times\pi/2$, and the step size is tuned during thermalization to an acceptance rate of $0.8$ and then kept fixed. This gives $4$ leapfrog steps at $L=6$ and $8$, $5$ at $L=10$ and $12$, and $6$ at $L=16$. Third, after each trajectory we flip $\phi\to-\phi$ with probability $1/2$, so that both signs of $m$ are sampled. Fourth, many chains run together in one batch. The flip, which is an exact symmetry, and any positive mass matrix leave the target invariant. For the jackknife errors, we leave out one block of one chain at a time. At $m^2=-1.9$, the reference consists of $16$ chains of $2\times10^5$ trajectories at $L=6$ and $32$ chains of $5\times10^5$ trajectories at $L=12$.
	
	\emph{Validation.} In the free theory, the measured propagators agree with $1/(k_a^2+m^2)$, and $U_4$ is compatible with zero. At $m^2=1$, the second implementation reproduces the reference from ten chains within $1\sigma$ for the four observables and the $49$ propagators. At $m^2=-1.9$ and $L=6$, an independent run of $32$ chains gives $\chi_2=11.1637(30)$, $U_{4,0}=0.50302(10)$, $U_4^{\rm loc}=0.31152(6)$, and a density of $0.54158(6)$. These values are within $1.3\sigma$ of the reference values $11.1626(74)$, $0.50271(22)$, $0.31133(13)$, and $0.54161(14)$. Finally, the other author ran the same code with different seeds and $16$ chains of $2\times10^5$ trajectories, and reproduced the references within $1.2\sigma$ at $m^2=1$ and at $m^2=-1.9$.
	
	\subsection{Locating the critical point}\label{sec:hmcscan}
	We determined the value $m^2=-1.9$ from an HMC scan with the second implementation at $\lambda=0.5$ and fixed cutoff $\Lambda=\pi$. The scan covers $(L,N)=(6,3)$, $(8,4)$, $(10,5)$, $(12,6)$ and $(16,8)$, that is, $\mathcal D=49$ to $289$, with $17$ values $m^2\in[-2.6,-1.0]$ and $16$ chains of $2\times10^5$ trajectories per point. All chains, for all values of $m^2$, run in one batch. Since the action depends on $m^2$ only through the term $\tfrac12m^2\sum_ac_a^2$, one batched evaluation of the other terms and their gradient serves all chains, and the mass term is added for each chain separately. We measure $U_4=1-\langle m^4\rangle/3\langle m^2\rangle^2$ and the second-moment correlation length $\xi_{\rm 2nd}^2=(C(0)/C(k_{\min})-1)/k_{\min}^2$, where $C(k)$ is the two-point function in momentum space.
	
	\begin{table}[htbp]
		\centering\small
		\begin{tabular}{ccccc}
			\toprule
			sizes & $m^{2*}$ ($U_4$) & $U_4^*$ & $m^{2*}$ ($\xi_{\rm 2nd}/L$) & $(\xi_{\rm 2nd}/L)^*$\\
			\midrule
			$6/8$ & $-1.8327(23)$ & $0.4727(12)$ & $-1.9416(16)$ & $0.6738(18)$\\
			$8/10$ & $-1.8705(23)$ & $0.4957(15)$ & $-1.9329(19)$ & $0.6619(28)$\\
			$10/12$ & $-1.8969(24)$ & $0.5149(18)$ & $-1.9316(25)$ & $0.6596(47)$\\
			$12/16$ & $-1.9171(14)$ & $0.5316(13)$ & $-1.9312(17)$ & $0.6588(42)$\\
			$6/12$ & $-1.8665(9)$ & $0.4880(5)$ & $-1.9354(8)$ & $0.6678(10)$\\
			$8/16$ & $-1.9003(7)$ & $0.5130(5)$ & $-1.9317(7)$ & $0.6603(12)$\\
			\bottomrule
		\end{tabular}
		\caption{Crossings of $U_4(m^2)$ and of $\xi_{\rm 2nd}/L$ between pairs of sizes, from a local cubic interpolation in $-2.1\le m^2\le-1.7$. We estimate the errors by redrawing the data points within their errors.}
		\label{tab:hmccrossings}
	\end{table}
	
	\begin{figure}[htbp]
		\centering
		\includegraphics[width=\linewidth]{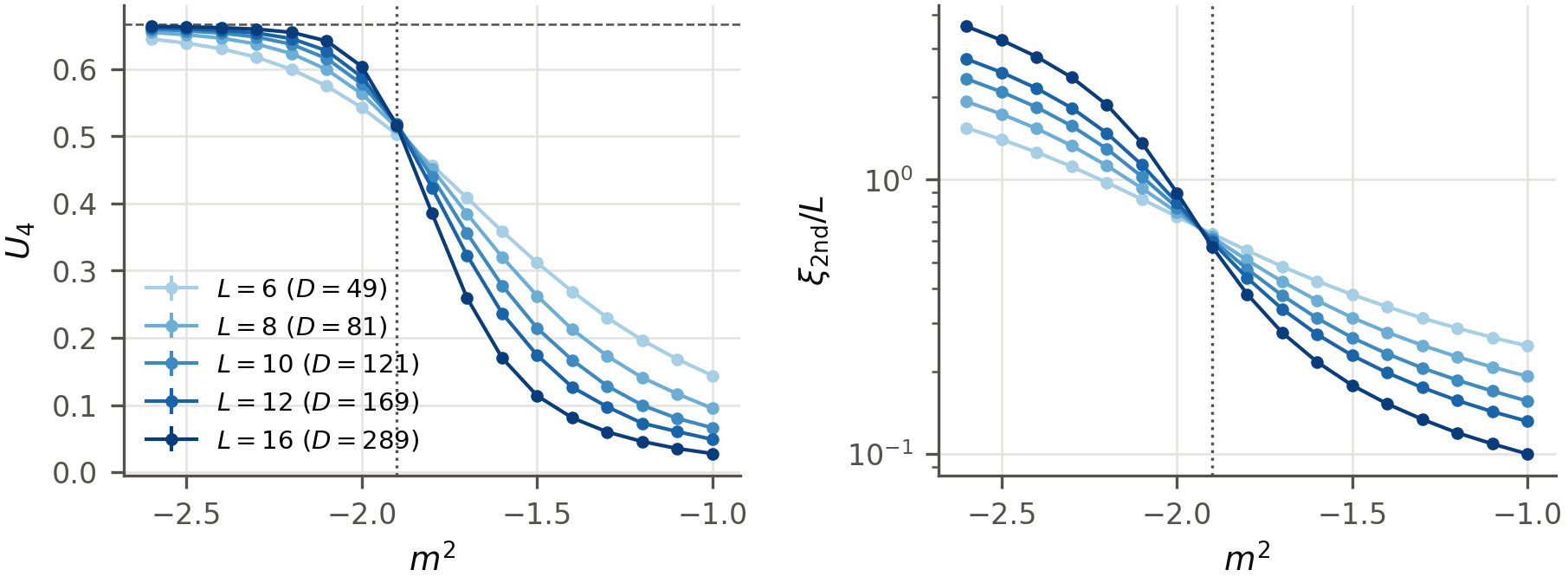}
		\caption{Binder cumulant of the zero mode (left) and $\xi_{\rm 2nd}/L$ (right) as functions of $m^2$ for $L=6$ to $16$ at fixed cutoff. The dashed line on the left shows the value $2/3$ for two sharp peaks, and the dotted lines mark $m^2=-1.9$.}
		\label{fig:hmcscan}
	\end{figure}
	
	The crossing of $\xi_{\rm 2nd}/L$ is stable at $m^{2*}\simeq-1.93$. The crossing of $U_4$ still drifts with $L$, toward $-1.92$, while $U_4^*$ increases toward the Ising value $0.611$ (Table~\ref{tab:hmccrossings} and Fig.~\ref{fig:hmcscan}). At this coupling, which is weak compared with the cutoff, the corrections to scaling are large, so we do not attempt to extract critical exponents. At $m^2=-1.9$, we find $U_4=0.503$, $0.513$, $0.517$, $0.519$, and $0.516$ for $L=6$, $8$, $10$, $12$, and $16$, with errors of $2$ to $5\times10^{-4}$, and $\xi_{\rm 2nd}/L$ decreases from $0.635$ to $0.570$. Hence, this point stays close to the crossing for all sizes. We validated the errors of $U_4$ by blocking, and they reach a plateau for blocks of $25$ to $5\times10^4$ trajectories at every size. Moreover, the integrated autocorrelation time of the $U_4$ estimator, which we obtain from its influence function, agrees with $\tau_{\rm int}(m^2)$ within errors. The autocorrelation times, in units of trajectories and with Madras--Sokal errors, are
	\begin{center}\small
		\begin{tabular}{lccccc}
			\toprule
			$L$ & $6$ & $8$ & $10$ & $12$ & $16$\\
			\midrule
			$\tau_{\rm int}(|m|)$ & $2.73(1)$ & $4.79(3)$ & $6.50(4)$ & $9.70(8)$ & $16.9(2)$\\
			$\tau_{\rm int}(m^2)$ & $2.64(1)$ & $4.55(2)$ & $6.02(4)$ & $8.96(7)$ & $15.5(2)$\\
			$\xi_{\rm 2nd}/L$ & $0.6346(5)$ & $0.6184(6)$ & $0.6057(6)$ & $0.5940(8)$ & $0.570(1)$\\
			\bottomrule
		\end{tabular}
	\end{center}
	These times do not follow a single power law. Over $L=6$ to $16$, they are described by an effective dynamical exponent $z\simeq1.9\pm0.2$, whose uncertainty is dominated by the choice of the fit window.
	
	\emph{The target at $m^2=-1.9$, $L=6$.} The distribution of $m$ is bimodal, with peaks at $|m|\simeq0.63$, and its value at $m=0$ is about $30\%$ of the maximum. The cumulants are $U_{4,0}\simeq0.50$ and $U_4^{\rm loc}\simeq0.31$, and the latter is six times larger than at $m^2=1$. The Hartree ensemble, with $\chi_2=3.834$ instead of $11.16$ and vanishing cumulants, misses this regime entirely.
	
	\section{Network ensembles}
	\label{sec:networks}
	
	\subsection{The parameter-space measure and naive HMC}\label{sec:measure}
	A neural network defines a family of functions $F_\theta(x)$, and a probability distribution $\probP(\theta)$ over its parameters turns this family into a random field~\cite{Halverson:2020trp,Demirtas:2023fir}, with correlation functions
	\begin{equation}
		G^{(n)}(x_1,\ldots,x_n)=\int\dd\theta\,\probP(\theta)\,F_\theta(x_1)\cdots F_\theta(x_n).
		\label{eq:nnftcorr}
	\end{equation}
	In the limit of infinite width with independent parameters, the field is Gaussian, that is, the theory is free. Interactions arise from corrections at finite width or from correlations between the parameters. Usually, NNFT starts from a given ensemble and computes its correlators. Here, we address the converse problem. Given the target~\eqref{eq:target}, we construct a distribution over parameters whose correlators are those of $\mu_\Lambda$.
	
	We generate the parameters as
	\begin{equation}
		\epsilon\sim\mathcal N(0,I),\qquad \theta=g_\beta(\epsilon),\qquad \phi(x;\epsilon)=F_{g_\beta(\epsilon)}(x).
		\label{eq:ensemble}
	\end{equation}
	Here, $F$ is the architecture and $\theta$ labels a field configuration, while the weights $\beta$ of the generator parametrize the ensemble and are trained. Expectation values are averages over independent draws of $\epsilon$. We denote the resulting measure on fields by $q_\beta$. Note that we do not assume that its density can be evaluated. The output of the network enters the target only through its coordinates, that is, through its $L^2$ projection onto $\mathscr F_\Lambda$,
	\begin{equation}
		c_a(\theta)=\int_\Omega\dd^dx\,e_a(x)\,F_\theta(x),
		\label{eq:coords}
	\end{equation}
	and $F_\theta=\sum_ac_a(\theta)e_a$ holds exactly if $F_\theta\in\mathscr{F}_\Lambda$.
	
	\emph{Pullback measure.} If the map $\theta\mapsto F_\theta$ from a $P$-dimensional parameter domain is an injective immersion, the metric on field space induces a volume measure on its image $\mathcal M$ through the area formula~\cite{evans1991measure,diaconis2013sampling},
	\begin{equation}
		G_{ij}(\theta)=\int_\Omega\dd^dx\,\frac{\partial F_\theta(x)}{\partial\theta_i}\frac{\partial F_\theta(x)}{\partial\theta_j},\qquad
		\dd\mu_{\mathcal M}(\theta)\propto e^{-S[F_\theta]}\sqrt{\det G(\theta)}\,\dd\theta.
		\label{Seq:metric}
	\end{equation}
	For $F_\theta\in\mathscr{F}_\Lambda$, the metric is $G=(\partial c/\partial\theta)^\top(\partial c/\partial\theta)$. If $P=\mathcal{D}$ and the map onto $\mathscr F_\Lambda$ is invertible, $\sqrt{\det G}$ is the usual Jacobian of a change of variables. If $P<\mathcal{D}$, it is the induced $P$-dimensional volume on $\mathcal M$, and the resulting measure is not the $\mathcal D$-dimensional target. If $P>\mathcal{D}$, the metric is necessarily singular. A distribution of the parameters whose pushforward is the target then requires a separate treatment of the fibers of the parametrization, for instance through the coarea formula or a gauge fixing. Reparametrization invariance alone does not single out a probability measure, since the induced volume can be multiplied by any scalar density.
	
	\emph{Naive HMC.} By naive HMC, we mean HMC in the network parameters with the action $S[F_\theta]$ alone as the potential. Even in the injective case, the correct potential is $S[F_\theta]-\tfrac12\log\det G(\theta)$, and computing this term and its derivatives can be expensive. Continuous redundancies of the parametrization make $G$ singular, and discrete symmetries lead to several preimages of the same field without a local loss of rank. HMC is thus not excluded in principle, but it fails when applied naively to arbitrary network weights.
	
	\subsection{Cos-net}\label{sec:cosnet}
	The Cos-net of NNFT~\cite{Halverson:2021aot} is $\phi=\sum_ia_i\cos(w_i\cdot x+b_i)$. We fix the frequencies $w_i$ to the momenta of the box, with one neuron for each pair $\pm k$ of retained momenta, so that both $(k_1,k_2)$ and $(k_1,-k_2)$ appear. At $L=6$, this gives $24$ neurons and a constant. The amplitude and phase of a neuron are polar coordinates for a pair of cosine and sine coefficients. In terms of $(a_i,b_i)$, the metric~\eqref{Seq:metric} would not be trivial, since $\sqrt{\det G}\propto\prod_ia_i$. Instead, we parametrize each neuron by its cosine and sine coefficients. These agree with the $c_a$ up to a fixed orthogonal transformation, so that
	\begin{equation}
		F_\theta(x)=\sum_{a=0}^{\mathcal{D}-1}\theta_a\,e_a(x),\qquad c(\theta)=\theta,\qquad G_{ab}=\delta_{ab},
		\label{eq:expansion}
	\end{equation}
	and naive HMC on this network is exact. In fact, it is the HMC of Section~\ref{sec:hmc}. The Cos-net ensemble then only has to learn the joint distribution of the coefficients, while the spatial features are fixed.
	
	\subsection{Projected SIREN}\label{sec:siren}
	Our second architecture changes only $F$ and keeps the target. Each configuration is a sinusoidal representation network (SIREN)~\cite{sitzmann2020implicit} with two hidden layers of width $h$,
	\begin{equation}
		\psi_\omega(x)=a\cdot\sin\!\Big(W_2\,\sin\!\big(\omega_0(W_1\gamma(x)+b_1)\big)+b_2\Big)+b_3,
		\qquad
		\gamma(x)=\Big(\cos\tfrac{2\pi x_\mu}{L},\ \sin\tfrac{2\pi x_\mu}{L}\Big)_{\mu=1,2},
		\label{eq:sirenfield}
	\end{equation}
	with weights $\omega=(W_1,b_1,W_2,b_2,a,b_3)$ and a fixed frequency scale $\omega_0$. We use $h=16$ and $\omega_0=6$, which gives $P=369$ weights per configuration. The field is the projection of $\psi_\omega$ onto the retained modes,
	\begin{equation}
		c_a(\omega)=\langle e_a,\psi_\omega\rangle_{\rm grid},\qquad \phi_\omega=\sum_ac_a(\omega)e_a\in\mathscr F_\Lambda ,
		\label{eq:sirenproj}
	\end{equation}
	so the action, its derivatives, and the HMC reference are the same as for the Cos-net.
	
	\emph{Periodic embedding.} The input of the network is $\gamma(x)$ rather than $x$. With $x$ as input, the rows of $W_1$ would be arbitrary real wave vectors, and $\psi_\omega$ would not be $L$-periodic. It would then jump across the boundary of the torus, and its Fourier coefficients would only decay as $1/|k|$. With $\gamma(x)$ as input, $W_1$ sets amplitudes rather than frequencies. Since $\sin(A\cos u+\dots)$ can be expanded in integer harmonics $j$ with coefficients given by the Bessel functions $J_j(A)$, every $\psi_\omega$ is smooth and periodic, while its harmonic content is still learned.
	
	\emph{Quadrature grid and aliasing.} Compositions of sinusoids generate all harmonics, so $\psi_\omega$ is not band-limited. We evaluate the scalar product in~\eqref{eq:sirenproj} on the quadrature grid of the action (Section~\ref{sec:phi4}), with $13^2$ points at $L=6$ and $25^2$ at $L=12$. On this grid, the harmonics of $\psi_\omega$ above the sampling frequency alias onto the retained modes, including the zero mode. A $52^2$ grid reproduces the exact $L^2$ projection~\eqref{eq:coords} to about $10^{-4}\sigma_{\rm H}$. For trained configurations, the map $\omega\mapsto c$ on the coarse grid differs from the exact projection by up to $3\%$ in the coefficients, and by up to $8\%$ in the zero mode. The coarse grid therefore defines a different nonlinear map $\omega\mapsto c$, rather than an approximation of the exact projection. This map is just as valid, because the identities that we train on only involve $c$, its image lies in $\mathscr F_\Lambda$, and it is still redundant, with a singular metric. Moreover, an update on the coarse grid is nine times cheaper than on the $52^2$ grid.
	
	\emph{Singular metric and naive HMC.} The pullback metric $G=(\partial c/\partial\omega)^\top(\partial c/\partial\omega)$ has rank at most $\mathcal D=49$, while there are $P=369$ weights. It is therefore singular, and its fibers have dimension at least $P-\mathcal D=320$ (Section~\ref{sec:measure}). Even along the nondegenerate directions, the volume factor varies strongly. On trained configurations, $\log{\rm pdet}\,G$, where ${\rm pdet}$ is the product of the nonzero eigenvalues, varies over a range of about $25$, so naive HMC would misweight configurations by factors of order $e^{12}$. A correct HMC in $\omega$ would need the force $\nabla_\omega S[c(\omega)]-\tfrac12\nabla_\omega\log{\rm pdet}\,G$ at every leapfrog step, which is about $150$ times as expensive per configuration as the force in $c$.
	
	\subsection{Generators}\label{sec:generators}
	Both generators draw $\epsilon\sim\mathcal N(0,I_{\mathcal D})$ and multiply the resulting $c$ by a random global sign $\zeta=\pm1$, which enforces the $\mathbb Z_2$ symmetry. They begin with the same multilayer perceptron, $\mathcal D\to64\to64$ with SiLU activations and $7\,360$ parameters at $\mathcal D=49$, which we call the trunk. They differ in the layers after the trunk, which we call the head.
	
	\emph{Cos-net.} The head outputs two vectors $u_\beta$ and $v_\beta$, which act on the Gaussian variables as
	\begin{equation}
		c=\zeta e^\ell\odot[\epsilon\odot(1+u_\beta(\epsilon))+v_\beta(\epsilon)] .
		\label{eq:generator}
	\end{equation}
	We initialize the final layer, which has $2\mathcal D$ outputs, to zero and the trainable scales $\ell_a$ to $\log\sigma_a$. Hence, the generator starts exactly at the Hartree ensemble~\eqref{eq:hartree}, which is the free Cos-net ensemble with the Hartree mass $M_{\rm H}$. It has $13\,779$ trainable parameters.
	
	\emph{Projected SIREN.} For each configuration, a hypernetwork draws the weights of the SIREN as
	\begin{equation}
		\omega=\omega_{\rm base}+g_\beta(\epsilon),
		\label{eq:hyper}
	\end{equation}
	Here, $g_\beta$ consists of the trunk followed by a linear layer with $P=369$ outputs, and $\omega_{\rm base}$ is a trainable offset. The ensemble has $31\,714$ trainable parameters, and its generator differs from that of the Cos-net only in the last linear layer. Since no weights are shared between configurations, the ensemble is a probability distribution over the weights of a SIREN, which is the defining object of an NNFT. The SIREN itself has no trainable parameters.
	
	\emph{Pretraining of the SIREN.} Since the SIREN generator has no direct Gaussian path from $\epsilon$ to $c$, it cannot start exactly at the Hartree ensemble. We therefore first pretrain it on the Hartree ensemble at the same $m^2$ and $L$. In whitened coordinates, the loss is the energy distance between generated configurations and fresh draws from $\mathcal N(0,I_{\mathcal D})$, plus ten times a sliced Wasserstein distance. The latter compares the sorted projections $u\cdot z$ with the exact Gaussian quantiles, along the $\mathcal D$ coordinate axes and along $64$ random directions per update. We add it because in dimension $49$, the energy distance alone is not sensitive to the tails of individual modes. Pretraining consists of $10\,000$ Adam updates on batches of $4096$, with a learning rate of $10^{-3}$ and a cosine decay to $5\%$, and it takes about $16$ minutes.
	
	\emph{Rank condition.} The generated distribution has a density on $\mathscr F_\Lambda$ only if $\mathrm{rank}(\partial c/\partial\epsilon)=\mathcal D$ almost everywhere. Otherwise, it is supported on a submanifold and cannot represent the target. In the SIREN generator, every draw passes through the trunk, so the rank is bounded by the smallest width, and every layer must be at least as wide as $\mathcal D$. The Cos-net generator, in contrast, passes $\epsilon$ to $c$ through the term $\epsilon\odot(1+u_\beta)$ in~\eqref{eq:generator}, so it has full rank. Computing the rank in double precision is cheap and requires no reference. All our generators at $L=6$ have full rank.
	
	\section{Schwinger--Dyson identities and probes}
	\label{sec:identities}
	
	\subsection{The identities}\label{sec:sd}
	Let $\calO$ be a sufficiently regular functional and $h$ a test function, which we call the \emph{detection function}. The change of $\calO$ along $h$ is
	\begin{equation}
		\delta_h \calO[\phi] = \left.\frac{\dd}{\dd t}\calO[\phi+th]\right|_{t=0} = \int_\Omega \dd^dx\, \frac{\delta \calO}{\delta \phi(x)}\,h(x).
	\end{equation}
	The Schwinger--Dyson identity $\langle\calO\,\delta S/\delta\phi(x)\rangle=\langle\delta\calO/\delta\phi(x)\rangle$ follows from $\int\mathcal D\phi\,\delta(\calO e^{-S})/\delta\phi(x)=0$. Integrating it against $h$ gives
	\begin{equation}
		\Big\langle \,\calO\, \delta_h S - \delta_h \calO \, \Big\rangle_{\mu_\Lambda}=0 .
		\label{Seq:sdh}
	\end{equation}
	Each pair $(h,\calO)$ thus gives an exact constraint on the target. For a trial ensemble, the left-hand side, which we call the \emph{residual}, does not vanish in general. It can be estimated from samples and used to train the ensemble. The natural detection functions are the basis functions themselves, $h=e_a$. A shift $\phi\to\phi+t\,e_a$ shifts $c_a$ by $t$ and leaves the other coordinates unchanged, so $\delta_{e_a}\calO=\partial\calO/\partial c_a$, and the identities become
	\begin{equation}
		\big\langle D_a\,\calO-\partial_{c_a}\calO\big\rangle_{\mu_\Lambda}=0 .
		\label{eq:sd}
	\end{equation}
	These are the integration-by-parts relations of the finite-dimensional measure~\eqref{eq:target}. Their derivation involves only the target. Since the shift $h$ does not depend on the field and $\dd^{\mathcal D}c$ is translation invariant, no Jacobian appears. In training, we adjust $\beta$ to reduce a set of residuals evaluated under $q_\beta$. This requires the action and the probes, but no reference values of correlators, no density of $q_\beta$, and no metric~\eqref{Seq:metric}.
	
	Two remarks restrict which probes are useful. First, for an even action, $\delta S/\delta\phi$ is odd in $\phi$. Hence, for an exactly $\mathbb Z_2$-symmetric ensemble, only the odd part of a probe contributes, and for even $\calO$ both sides of~\eqref{eq:sd} vanish identically. Second, a finite family of probes only tests part of the hierarchy. If the residuals vanish, the measure is therefore not necessarily the target. Conversely, a residual that differs significantly from zero proves a violation, even if some correlators agree with their reference values.
	
	\emph{Relation to parameter-space identities.} Schwinger--Dyson and Ward identities can also be written in the parameter space of an NNFT~\cite{Ferko:2026kkm}. For a parameter density $\probP(\theta)$ and a vector field $\xi(\theta)$, the invariance of $\int\dd\theta\,\probP(\theta)\,\calO$ under $\theta\to\theta+\varepsilon\xi(\theta)$ gives, up to boundary terms,
	\begin{equation}
		\big\langle\xi\cdot\partial_\theta\calO\big\rangle_\probP=-\big\langle B_\xi\,\calO\big\rangle_\probP ,\qquad
		B_\xi=\xi\cdot\partial_\theta\log \probP+\partial_\theta\!\cdot\xi .
		\label{eq:paramsd}
	\end{equation}
	The first term of $B_\xi$ requires the score of the parameter distribution, and the second the Jacobian of the displacement. Reference~\cite{Ferko:2026kkm} uses these identities to characterize the symmetries and anomalies of given ensembles. In contrast, we derive~\eqref{Seq:sdh} in field space for the target, and we only evaluate it on generated configurations. Hence, neither $\probP(\theta)$ nor a Jacobian of the parametrization enters.
	
	\subsection{\texorpdfstring{The triple $(\mathscr H,\mathscr F,\mathscr O)$ and what the identities define}{The triple (H,F,O) and what the identities define}}
	\label{sec:triple}
	Equation~\eqref{Seq:sdh} involves three independent choices. The detection functions $h\in\mathscr H$ specify the directions along which we impose the field equation. The architecture $F$ determines the set $\mathscr F=\{F_\theta\}$ of fields that the networks can reach. The probes $\calO\in\mathscr O$ select which part of the hierarchy is tested. Training imposes exactly the finite set of constraints
	\begin{equation}
		\big\langle\,\calO\,\delta_hS-\delta_h\calO\,\big\rangle_{q_\beta}=0, \qquad (h,\calO)\in\mathscr H\times\mathscr O ,
		\label{eq:momentfamily}
	\end{equation}
	and nothing else. Note that, unlike in~\eqref{Seq:sdh}, the expectation values are taken under $q_\beta$ rather than $\mu_\Lambda$.
	
	\emph{Measure or moments.} The Cos-net corresponds to the triple $(e_a,e_a,\calO)$. The basis provides the detection functions and spans the reachable fields, which is why naive HMC is exact. The projected SIREN, $(e_a,P_\Lambda\text{SIREN},\calO)$, separates $\mathscr F$ from $\mathscr H$, but by construction its image lies in $\mathscr{F}_\Lambda$. In both cases, $\mathscr H$ is a complete basis of a finite-dimensional space that contains the image of $F$. The identities~\eqref{eq:sd} for all $a$, together with a complete family of probes, then determine the measure~\eqref{eq:target} itself. If $F$ can leave $\mathrm{span}\,\mathscr H$, this equivalence is lost, and the constraints~\eqref{eq:momentfamily} only determine a family of moments. For example, an unprojected SIREN generates harmonics at all frequencies, so the generated field has components outside $\mathscr{F}_\Lambda$, while $\mathscr H=\{e_a\}$ only tests its low modes. The remaining modes are not constrained directly. However, they are not decoupled either, because $\delta_hS$ involves the full field through the interaction, for instance through $\int e_a\phi^3$ for a quartic action. Whatever this indirect constraint leaves open is fixed by the inductive bias of the architecture and by the optimization. The ultraviolet sector is then neither free nor specified, and it need not be unique.
	
	\emph{Weighting the detection functions.} The regulator, here the space $\mathscr{F}_\Lambda$, is part of the definition of the target. Weighting the detection functions, in contrast, changes how sensitive the objective is to each identity, but not its zeros. For $h_a=K_a\,e_a$ with $K_a=K(|k_a|/\Lambda)>0$, the linearity of~\eqref{Seq:sdh} in $h$ gives $R_{h_a}[\calO]=K_a\,R_{e_a}[\calO]$, and a quadratic loss becomes $\sum_{a,b}K_a^2|R_{a,b}|^2$. This is a spectral weighting of the residuals. The whitening~\eqref{eq:whitening} is a weighting of this kind, with $K_a=\sigma_a$. If some $K_a$ vanish, the corresponding constraints are removed, and the corresponding modes are left undetermined rather than set to zero. A profile $K$ is therefore not a regulator.
	
	\emph{Relation to the no-go theorems.} Refs.~\cite{Harvey:2026iqd,Ferko:2026luj} show that, in $d\geq2$, a network ensemble that is defined pointwise, at finite width and with finite variance at every point, must violate reflection positivity or cluster decomposition if it is taken as \emph{the definition} of a Euclidean field theory. Our construction is different. The theory is defined by the regulated measure~\eqref{eq:target}. This is a finite-dimensional object, and, like a lattice discretization, it is not expected to satisfy the axioms of a continuum theory. The network ensemble is an \emph{approximation} of this measure, and the residuals~\eqref{eq:momentfamily} measure how good it is. For a nonlinear architecture, it is the projection onto the retained modes that allows this interpretation. The projection keeps $q_\beta$ supported in $\mathscr{F}_\Lambda$, so the statement $q_\beta\approx\mu_\Lambda$ is well defined and the same HMC reference applies. Without the projection, the network ensemble would again define the theory, and the no-go theorems would apply. Note also that the identities~\eqref{eq:momentfamily} never involve the variance $\langle\phi(x)^2\rangle$ at a point, which is one of the assumptions of the no-go theorems. We do not claim that this avoids them, though. A divergent pointwise variance would require output weights with heavy tails, which is a property of the parameter distribution rather than of the architecture, and it would not by itself produce the behavior at coincident points that is required in $d\ge2$.
	
	Table~\ref{tab:triple} summarizes these cases.
	
	\begin{table}[htbp]
		\centering\footnotesize
		\begin{tabular}{lp{0.135\linewidth}p{0.135\linewidth}p{0.155\linewidth}p{0.155\linewidth}p{0.155\linewidth}}
			\toprule
			& $(\delta_x,\text{lattice},\calO)$ & $(e_a,e_a,\calO)$ & $(e_a,P_\Lambda\text{SIREN},\calO)$ & $(e_a,\text{SIREN},\calO)$ & $(K_ae_a,\text{SIREN},\calO)$ \\
			& \emph{lattice} & \emph{Cos-net, this paper} & \emph{projected SIREN, this paper} & sharp $\mathscr H$ & weighted $\mathscr H$ \\
			\midrule
			Object defined & measure & measure $\mu_\Lambda$ & measure $\mu_\Lambda$ & moment family & moment family \\
			HMC reference & exact & exact & exact & none & none \\
			Naive HMC & exact & exact & fails & fails & fails \\
			Pullback metric $G$ & $\delta_{xy}$ & $\delta_{ab}$ & nontrivial, singular & nontrivial, singular & nontrivial, singular \\
			Ultraviolet sector & lattice spacing & sharp cutoff & sharp cutoff & not tested, indirectly constrained & not tested, indirectly constrained \\
			Role of $\mathscr H$ & merged with $F$ & merged with $F$ & separated from $F$ & detection only & weighted detection \\
			Scope of~\cite{Harvey:2026iqd,Ferko:2026luj} & not applicable & not applicable & not applicable & applicable & applicable \\
			\bottomrule
		\end{tabular}
		\caption{The three choices $(h,F,\calO)$ and what the resulting construction defines. $\delta_x$ denotes detection functions localized on the lattice sites, and $P_\Lambda$ the projection onto the retained modes, evaluated by quadrature. ``Not applicable'' means that the ensemble approximates an explicitly regulated finite-dimensional measure rather than defining a continuum theory. It does not mean that the obstructions of Refs.~\cite{Harvey:2026iqd,Ferko:2026luj} are avoided in their own setting. The choice of probes $\calO$ does not affect this classification.}
		\label{tab:triple}
	\end{table}
	
	In the rest of this section, we specify the probes. We write all of them in the whitened coordinates~\eqref{eq:whitening}, which does not change the zeros of~\eqref{eq:sd}.
	
	\subsection{Fixed probes}\label{sec:probes}
	For linear probes and Hermite cubics, the residuals are
	\begin{align}
		\calO=z_b &:\quad R_{2,ab}=\langle D_a^z z_b\rangle_q-\delta_{ab},
		\label{eq:r2}\\
		\calO=H_3(z_b)=z_b^3-3z_b &:\quad R_{4,ab}=\langle D_a^z H_3(z_b)\rangle_q-3\delta_{ab}\langle z_b^2-1\rangle_q .
		\label{eq:r4}
	\end{align}
	A third family of probes is based on the cubic vertex,
	\begin{equation}
		\calO_b=T_b/\nu_b,\qquad \nu_b^2=\Var_\HH(T_b),
		\qquad
		R_{6,ab}=\frac{\langle D_a^zT_b\rangle_q}{\nu_b}-\frac{3\sigma_a}{\nu_b}\int_\Omega\dd^dx\,e_a(x)e_b(x)\langle\phi(x)^2\rangle_q ,
		\label{eq:r6}
	\end{equation}
	where $T_b$ is defined below~\eqref{eq:action}, and we estimate $\nu_b$ once from independent Hartree samples and then keep it fixed. We keep all pairs $(a,b)$, so each family is a $\mathcal D\times\mathcal D$ matrix, and there are $3\mathcal D^2=7203$ identities at $\mathcal D=49$. For the fixed probes, we minimize
	\begin{equation}
		\mathcal L_{\rm SD}=\norm{R_2}_F^2+w_4\norm{R_4}_F^2+w_6\norm{R_6}_F^2 .
		\label{eq:loss}
	\end{equation}
	At each update, we estimate the residuals from two independent batches, which gives $\widehat R^{(1)}$ and $\widehat R^{(2)}$, and we replace each squared norm by $\langle\widehat R^{(1)},\widehat R^{(2)}\rangle_F$. This estimator is unbiased and can be negative. If we instead squared a single noisy estimate, we would add a variance term that depends on the parameters and can create a spurious minimum. Since the generators enforce the $\mathbb Z_2$ symmetry (Section~\ref{sec:generators}), the identity $\langle D_a^z\rangle=0$ of the constant probe holds exactly in expectation, and we omit it.
	
	The Hartree ensemble satisfies all identities in $R_2$ exactly, so linear probes are not sufficient. In fact, it is the self-consistent solution of the SD hierarchy truncated at second moments. More generally, a finite family of fixed probes only constrains a truncation of the hierarchy, and a generator can satisfy it with a self-consistent solution of that truncation.
	
\begin{figure}[htbp]
		\centering
		\includegraphics[width=0.49\linewidth]{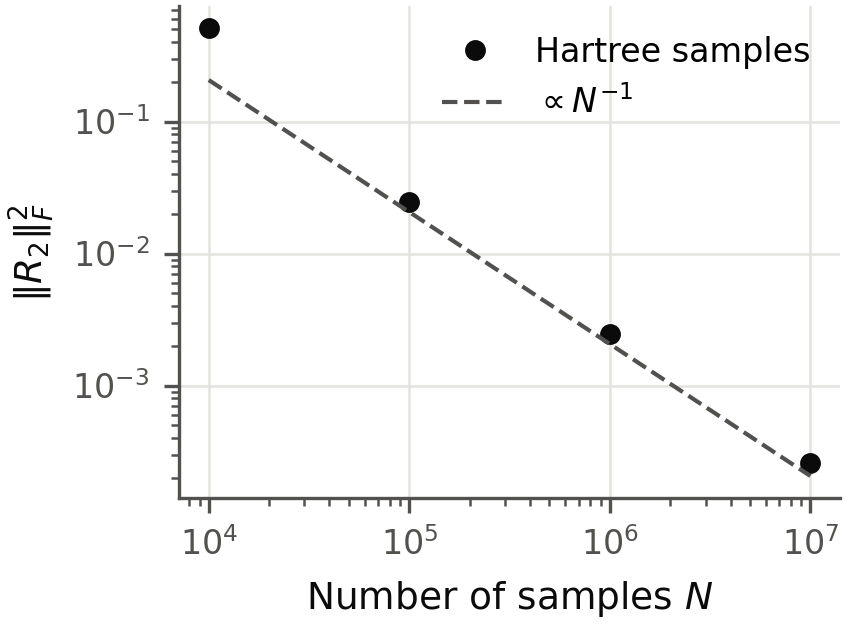}
		\caption{Squared Frobenius norm of the estimated linear residual $R_2$ of~\eqref{eq:r2} on $N$ exact samples of the Hartree ensemble. Dashed line: $\propto N^{-1}$.}
		\label{fig:hartreeR2}
	\end{figure}

	\begin{proposition}
		\label{prop:hartree}
		Let $q$ be a centered Gaussian ensemble on $\mathscr{F}_\Lambda$ with covariance $\Sigma_{ab}=\langle c_ac_b\rangle_q$ and translation-invariant $\langle\phi(x)^2\rangle_q$. Then $R_2=0$ holds if and only if $\Sigma$ is the Hartree covariance~\eqref{eq:hartree}.
	\end{proposition}
	\begin{proof}
		By Wick's theorem, $\langle c_b\,\phi(x)^3\rangle=3\langle c_b\,\phi(x)\rangle\langle\phi(x)^2\rangle$, with $\langle c_b\phi(x)\rangle=\sum_d\Sigma_{bd}e_d(x)$. With $\langle\phi(x)^2\rangle=v$ constant, projection on $e_a$ gives $\langle c_bT_a\rangle=3v\sum_d\Sigma_{bd}\int_\Omega e_ae_d=3v\Sigma_{ab}$, by orthonormality and the symmetry of $\Sigma$. Hence, from~\eqref{eq:action},
		\begin{equation}
			\langle D_ac_b\rangle=(k_a^2+m^2+12\lambda v)\,\Sigma_{ab} .
			\label{eq:hartreesd}
		\end{equation}
		Since $R_{2,ab}=(\sigma_a/\sigma_b)\langle D_ac_b\rangle-\delta_{ab}$, $R_2=0$ is equivalent to $\langle D_ac_b\rangle=\delta_{ab}$, that is, to $\Sigma_{ab}=\delta_{ab}/(k_a^2+m^2+12\lambda v)$, so the covariance is diagonal. Since the variance is constant in space, orthonormality gives $v=V^{-1}\operatorname{tr}\Sigma$, and with $M^2=m^2+12\lambda v$ this is the gap equation~\eqref{eq:hartree}. Conversely, the Hartree covariance has a variance that is constant in space, and it satisfies~\eqref{eq:hartreesd} with right-hand side $\delta_{ab}$.
	\end{proof}
	Figure~\ref{fig:hartreeR2} confirms the proposition numerically. On $N$ exact Hartree samples, the estimated $R_2$ contains only sampling noise, and $\|R_2\|_F^2$ decreases as $N^{-1}$ without a plateau, with a slope of $-0.99$ between $N=10^5$ and $10^7$.
	
	The Hartree ensemble thus satisfies the two-point SD identities exactly, although its connected fourth moments vanish. Hence, if we train with linear probes only, the Hartree ensemble is an exact minimum, provided that the generator can represent it. This is a property of the objective, and it is the reason why we add cubic probes. The Hermite probes exclude the Hartree ensemble for $\lambda>0$. Under Hartree, $z_b$ is standard normal, and Wick contraction gives $\langle\phi(x)^3H_3(z_b)\rangle_\HH=6\sigma_b^3e_b(x)^3$, hence
	\begin{equation}
		R_{4,ab}^{\HH}=24\lambda\sigma_a\sigma_b^3\int_\Omega\dd^dx\,e_a(x)e_b(x)^3,\qquad R_{4,aa}^{\HH}>0\quad(\lambda>0).
	\end{equation}
	
	\subsection{A catalog of explicit identities}\label{sec:catalog}
	In addition to the fixed probes, we use a larger catalog of explicit identities, with detection functions localized at points in space as well as single modes. For a fixed direction $h=\sum_ah_ae_a$ and an odd observable $\calO(c)$, each identity reads $\langle Y_h\rangle=0$ with
	\begin{equation}
		Y_h(c)=T_1-T_2,\qquad T_1=\calO\,h\cdot\nabla_cS,\qquad T_2=h\cdot\nabla_c\calO .
	\end{equation}
	The local identities use the projected point source $h=P_\Lambda\delta_y$, that is, $h_a=e_a(y)$. For this source, $h\cdot\nabla_cS=g(y)$ with $g(x)=\sum_ae_a(x)\,\partial S/\partial c_a$, and $h\cdot\nabla_c\phi(x)=K(x-y)$, where $K(r)=\sum_ae_a(0)e_a(r)$ is the kernel of $P_\Lambda$. These are identities of the regulated theory. The source is the projected delta function, and the contact term involves $K$ instead of $\delta(x-y)$.
	
	\emph{Families.} The catalog consists of $11$ families (Table~\ref{tab:probefamilies}). The local families evaluate the field on the $13\times13$ grid, and for a given power, every point $y$ and every separation $r$ on the grid give an identity. Identities that are related by translations, that is, with the same $r$, or by the eight symmetries of the square lattice have the same expectation value, and we average over them. With $-6\le r_x,r_y\le6$, the separations fall into $28$ classes $(i,j)=(\min(|r_x|,|r_y|),\max(|r_x|,|r_y|))$, so each local family contains $28$ probes. The mode families use $h=e_a$. Modes with the same $k_a^2$ are related by translations and lattice symmetries, and we average over them as well. This gives one probe per shell, with $10$ shells at $L=6$, or $9$ without the zero mode. In total, there are $4\times28+2\times28+3\times10+2\times9=216$ identities. The averages make the catalog compact and reduce the noise, but they only test the symmetric part of each identity. At $L=12$, the same construction gives $679$ identities.
	
	\begin{table}[htbp]
		\centering\small
		\begin{tabular}{llp{0.440\linewidth}lc}
			\toprule
			family & direction $h$ & observable $\calO$; \quad $T_1$, $T_2$ & parameter & probes\\
			\midrule
			\texttt{L1}, \texttt{L3}, \texttt{L5}, \texttt{L7} & $P_\Lambda\delta_y$ & $\phi(y+r)^n$, $n=1,3,5,7$; \quad $T_1=\langle\phi(y+r)^ng(y)\rangle$, $T_2=nK(r)\langle\phi^{n-1}\rangle$ & class of $r$ & $4\times28$\\
			\texttt{B12} & $P_\Lambda\delta_y$ & $\phi(y)\phi(y+r)^2$; \quad $T_2=K(0)\langle\phi^2\rangle+2K(r)\langle\phi(y)\phi(y+r)\rangle$ & class of $r$ & $28$\\
			\texttt{B21} & $P_\Lambda\delta_y$ & $\phi(y)^2\phi(y+r)$; \quad $T_2=2K(0)\langle\phi(y)\phi(y+r)\rangle+K(r)\langle\phi^2\rangle$ & class of $r$ & $28$\\
			\texttt{M1}, \texttt{M3}, \texttt{M5} & $e_a$ & $c_a^n$, $n=1,3,5$; \quad $T_1=\langle c_a^n\partial_aS\rangle$, $T_2=n\langle c_a^{n-1}\rangle$ & shell of $a$ & $3\times10$\\
			\texttt{Ma00} & $e_a$ & $c_ac_0^2$, $a\neq0$; \quad $T_2=\langle c_0^2\rangle$ & shell of $a$ & $9$\\
			\texttt{M0aa} & $e_0$ & $c_0c_a^2$, $a\neq0$; \quad $T_2=\langle c_a^2\rangle$ & shell of $a$ & $9$\\
			\bottomrule
		\end{tabular}
		\caption{The $11$ families of the catalog, with $216$ identities at $L=6$. \texttt{L1} is a local version of $R_2$, \texttt{L3} of $R_6$, and \texttt{M3} of the diagonal of $R_4$. The families \texttt{L5}, \texttt{L7}, \texttt{B12}, \texttt{B21}, \texttt{M5}, \texttt{Ma00} and \texttt{M0aa} are not constrained by the fixed-probe loss~\eqref{eq:loss}. \texttt{Ma00} and \texttt{M0aa} test the correlations with the zero mode.}
		\label{tab:probefamilies}
	\end{table}
	
	\subsection{Learned probes: Fisher neural sampling}\label{sec:fns}
	Instead of fixing the probes, we can let a vector field $f_\eta(z)$, the critic, provide one probe for each direction $e_a$, with its component $f_{\eta,a}$ in the role of $\calO$. Summing the corresponding residuals and adding a quadratic penalty that keeps the critic finite gives the objective
	\begin{equation}
		J(\beta,\eta)=\Big\langle\sum_a\bigl[\partial_{z_a}f_{\eta,a}(z)-D_a^z f_{\eta,a}(z)\bigr]-\gamma\norm{f_\eta(z)}^2\Big\rangle_{q_\beta},\qquad \min_\beta\max_\eta J .
		\label{eq:fisher}
	\end{equation}
	This method is known as Fisher neural sampling (FNS)~\cite{hu2018stein}. The parameter $\gamma>0$ controls the amplitude of the probes and has nothing to do with the coupling $\lambda$. We use $\gamma=1$ throughout.
	
	\emph{Optimal critic.} Let $s_p=-D^z$ be the score of the target and $s_q=\nabla_z\log q$ that of the ensemble. For a density that decays fast enough, integration by parts gives $\langle\nabla_z\!\cdot f\rangle_q=-\langle s_q\cdot f\rangle_q$, hence $J(f)=\langle(s_p-s_q)\cdot f-\gamma\norm{f}^2\rangle_q$. Completing the square gives
	\begin{equation}
		f^*=\frac{s_p-s_q}{2\gamma},\qquad
		J_{\max}=\sup_f J=\frac1{4\gamma}\langle\norm{s_p-s_q}^2\rangle_q,
		\qquad
		J(f)=J_{\max}-\gamma\langle\norm{f-f^*}^2\rangle_q .
		\label{eq:optimum}
	\end{equation}
	Up to the factor $1/4\gamma$, $J_{\max}$ is the Fisher divergence between $q$ and $p$~\cite{hyvarinen2005estimation,lyu2009interpretation}. It vanishes if and only if the scores agree $q$-almost everywhere, which for positive densities on a connected domain means $q=p$. If $q$ has no density on $\mathscr F_\Lambda$ because its rank is too small (Section~\ref{sec:generators}), the Fisher divergence is infinite. The objective only involves $\nabla_z\!\cdot f$ and the action, so the score $s_q$ is never evaluated and only enters through the value of the optimum. For any critic, \eqref{eq:optimum} gives $J(f_\eta)\leq J_{\max}$, so the measured objective is a lower bound on the Fisher divergence. Hence, a value that is significantly positive on independent configurations proves $q\neq p$, while a small value may simply mean that the critic is too weak.
	
	\emph{Amplitude and shape.} We write $\mathcal S(f)=\langle\nabla_z\!\cdot f-D^z\!\cdot f\rangle_q$ and $\mathcal P(f)=\langle\norm{f}^2\rangle_q$, so $J=\mathcal S-\gamma\mathcal P$. At the optimum, $\mathcal S(f^*)=2J_{\max}$ and $\gamma\mathcal P(f^*)=J_{\max}$. For any fixed $f$, $J(tf)$ is maximal in $t$ when $\mathcal S/\gamma\mathcal P=2$. A ratio of $2$ therefore shows that the critic has the right amplitude, but not that it has the right shape.
	
	\emph{Generator updates.} The generator minimizes $J$ with the critic weights fixed. The gradients flow through the generated configurations, the critic, its divergence, and the target score, and $\log q_\beta$ never enters. By the envelope (Danskin) theorem, $\nabla_\beta\max_\eta J=\partial_\beta J|_{\eta=\eta^*(\beta)}$, so this descent follows the gradient of the Fisher divergence only if the critic is at its optimum. If the critic lags behind, it provides an outdated direction. The generator can then lower $J$ by moving to where the critic is blind. This can lead to oscillations, or to a small value of $J$ during training that does not indicate convergence. To keep the critic close to its optimum, we use several critic updates per generator update, $n_c>1$, and a larger learning rate for the critic. For the same reason, we never use the value of $J$ of the training critic to assess a generator.
	
	\emph{Normalization by Hartree.} Since $z_a=c_a/\sigma_a$, $4\gamma J_{\max}=\langle\sum_a\sigma_a^2(\partial_{c_a}\log p-\partial_{c_a}\log q)^2\rangle_q$. Each mode is weighted by its Hartree variance, so the value of $J$ depends on this convention. We therefore report $J/J^*$, where $J^*$ is $J_{\max}$ for the Hartree ensemble with the same weights. We know $J^*$ exactly, because the Hartree score is $s_\HH=-z$ and
	\begin{equation}
		(s_p-s_\HH)_a=-4\lambda\sigma_a(T_a-3v_\HH c_a)
		\label{eq:oracle}
	\end{equation}
	is a known Wick-ordered cubic polynomial, so $J^*=\tfrac14\langle\norm{s_p-s_\HH}^2\rangle_\HH$ is an average under the Hartree ensemble. We find $J^*=0.1146$ at $m^2=1$ and $4.149$ at $m^2=-1.9$ for $L=6$, and $14.61$ at $m^2=-1.9$ for $L=12$. At $L=6$, $J^*$ is $36$ times larger near the critical point than at $m^2=1$, so the generators start much farther from the target. Since $J^*$ is known, we can train a critic against exact samples of the Hartree ensemble, without using~\eqref{eq:oracle}, and compare the value it reaches with $J^*$. We call this the \emph{calibration} of a critic architecture.
	
	\section{Training and evaluation}
	\label{sec:training}
\begin{figure}[htbp]
		\centering
		\includegraphics[width=\linewidth]{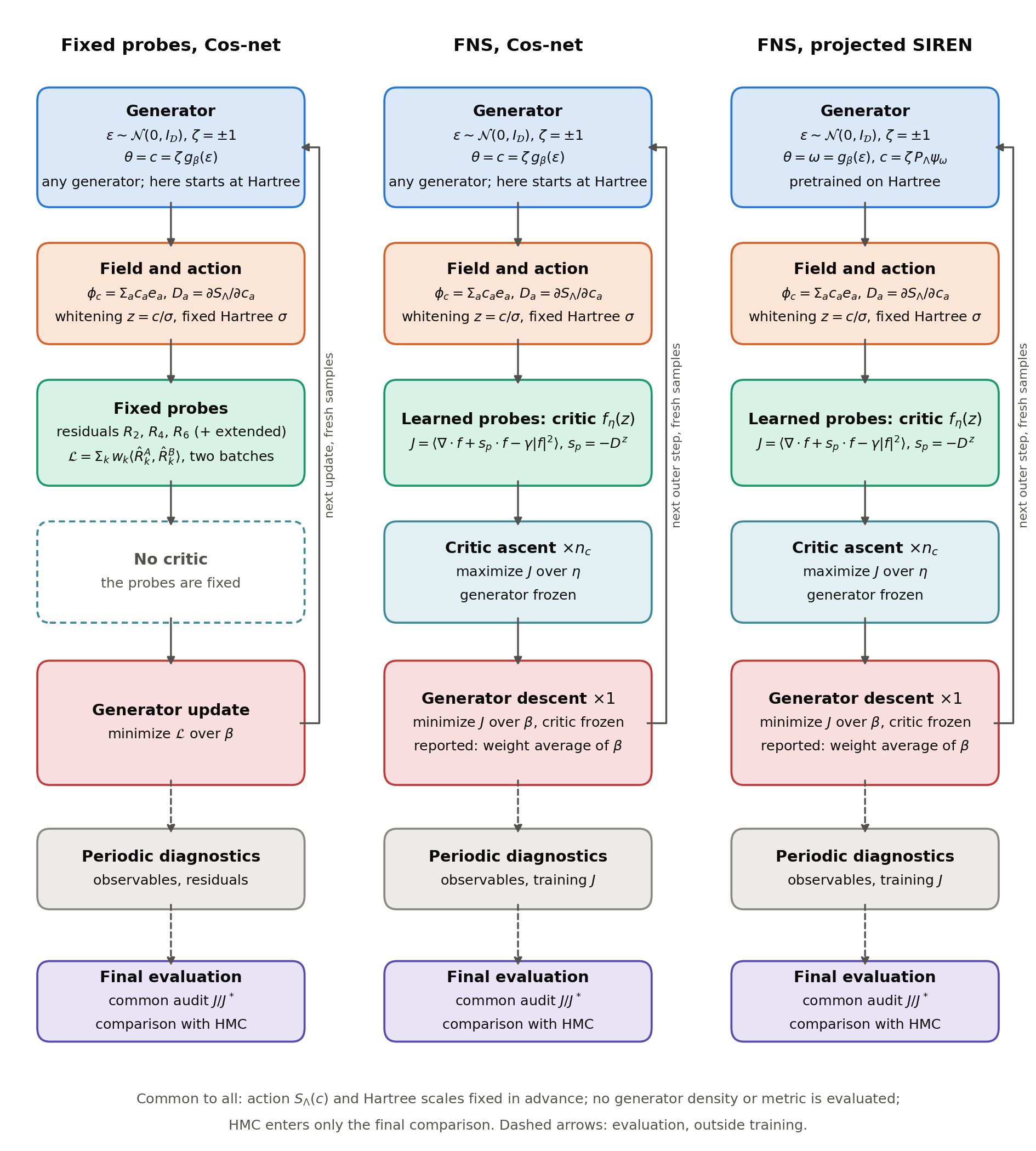}
		\caption{Training loops of the three constructions, namely fixed probes and FNS with the Cos-net, and FNS with the projected SIREN. Each row shows the same stage, and each color has the same role in all columns. The generator $g_\beta$ maps Gaussian latent variables to the network parameters $\theta$, which are the coefficients $c$ for the Cos-net and the SIREN weights $\omega$ for the projected SIREN (Section~\ref{sec:generators}). The fixed probes draw two independent batches per update for the paired estimator and have no critic in the loss. FNS alternates $n_c$ ascent steps of the critic with one descent step of the generator. Table~\ref{tab:protocols} lists the learning rates, $n_c$, and the lengths of the runs. Dashed arrows indicate the measurements during training and the final evaluation, which do not enter training.}
		\label{fig:workflow}
	\end{figure}

	We compare three constructions for the same target, namely (a) fixed probes with the Cos-net, (b) learned probes (FNS) with the Cos-net, and (c) FNS with the projected SIREN. Constructions (a) and (b) differ only in the probes, while (b) and (c) differ in the architecture and in the head of the generator. In a variant of (a), the extended fixed probes, we add families of the catalog to the loss. Figure~\ref{fig:workflow} shows the training loops, and Table~\ref{tab:protocols} lists the training settings. We train all networks with Adam.
	
	\begin{table*}[htbp]
		\centering\footnotesize
		\begin{tabular}{lcccccc}
			\toprule
			& \multicolumn{2}{c}{(a) fixed probes, Cos-net} & \multicolumn{2}{c}{(b) FNS, Cos-net} & \multicolumn{2}{c}{(c) FNS, projected SIREN}\\
			\cmidrule(lr){2-3}\cmidrule(lr){4-5}\cmidrule(lr){6-7}
			& $m^2=1$ & $m^2=-1.9$ & $m^2=1$ & $m^2=-1.9$ & $m^2=1$ & $m^2=-1.9$\\
			\midrule
			generator updates & $10\,000$ & $30\,000$ & $200\,000$ & $200\,000$ & $200\,000$ & $25\,000$\\
			batch & $2\times65\,536$ & $2\times65\,536$ & $4096$ & $65\,536$ & $4096$ & $65\,536$ ($4\times16\,384$)\\
			learning rate (generator) & $10^{-3}$ & $10^{-4}$ & $5\times10^{-5}$ & $10^{-4}$ & $5\times10^{-5}$ & $5\times10^{-5}$\\
			learning rate (critic), $n_c$ & --- & --- & $3\times10^{-3}$, $5$ & $3\times10^{-3}$, $5$ & $3\times10^{-3}$, $5$ & $3\times10^{-3}$, $5$\\
			schedule & constant, warm-up $500$ & constant & cosine after $10^5$ & constant & cosine after $10^5$ & cosine after $2\times10^4$\\
			weight average & no & no & $0.9998$ & $0.9998$ & $0.9998$ & $0.9998$\\
			clipping (generator, critic) & $10$ & $10$ & $1$, $10$ & $1$, $10$ & $1$, $10$ & $1$, $10$\\
			seeds & $5$ & $5$ & $5$ & $5$ & $6$ & $5$\\
			time per run & $585$\,s (A100) & $870$\,s (A100) & $2.0$\,h (A100) & $5.5$\,h (A100) & $2.6$\,h (RTX 4090) & $1.6$\,h (RTX 4090)\\
			\bottomrule
		\end{tabular}
		\caption{Training settings at $L=6$. With a cosine schedule, both learning rates decay to $5\%$ of their initial values by the end of the run. The weight average is an exponential moving average of the generator weights with the given decay factor, and it does not enter training. For the fixed probes, the batch size refers to each of the two independent batches of the paired estimator. The extended fixed probes take $3480$\,s per run at $m^2=-1.9$. Before FNS, the SIREN generators are pretrained with $10\,000$ updates (Section~\ref{sec:generators}).}
		\label{tab:protocols}
	\end{table*}
	
	\subsection{Fixed probes}\label{sec:trainfixed}
	The Cos-net generator~\eqref{eq:generator} starts at the Hartree ensemble and minimizes the loss~\eqref{eq:loss} with $w_4=w_6=1$. We estimate each residual from two independent batches of $65\,536$ configurations. Such large batches are needed because the fluctuations of the $7203$ identities from one configuration to the next are large compared with their expectation values. Near the critical point, we lower the learning rate to $10^{-4}$ and train for $30\,000$ updates. The reason is that the Hermite probes $H_3(z_b)$ are normalized for a standard normal variable, whereas at this point the whitened zero mode has a variance of about $3$ and a bimodal distribution. Hence, $z_0^3$ dominates the residuals and their gradients. With the learning rate of $m^2=1$, these gradients are clipped at every update, and training is unstable. We also train a critic alongside the generator to monitor training. It does not act on the generator, and we do not use its values below.
	
	\emph{Extended fixed probes.} For the extended fixed probes, we add the catalog families \texttt{L5}, \texttt{B12}, \texttt{Ma00} and \texttt{M5} to the loss at $m^2=1$, which gives $75$ additional identities, and we train two seeds. At $m^2=-1.9$, we also add \texttt{M0aa}, which gives $84$ identities, and we train five seeds. These families test high local powers of the field, three-point correlations, and correlations with the zero mode, none of which is constrained by the loss~\eqref{eq:loss}. We divide each added residual by its standard deviation per configuration under the initial Hartree ensemble, which we compute once and then keep fixed, and we use the same paired estimator.
	
	\subsection{Learned probes}\label{sec:trainfns}
	The critic is an odd network, $f_\eta(-z)=-f_\eta(z)$, with two hidden layers of width $128$ and SiLU activations. We initialize it by training it against the exact Hartree ensemble at the same $m^2$ and $L$, so it does not need a warm-up phase. Each update of the critic or the generator uses a fresh batch. During a critic update, the generator is fixed. During a generator update, the critic weights are fixed, while the gradients flow through the action, the critic, and its divergence. At a given $m^2$, we train both architectures with the same settings, except for the batch size and the schedule near the critical point (Table~\ref{tab:protocols}). There, the Cos-net uses constant learning rates and a larger learning rate for the generator, because a cosine decay that starts after $10^5$ updates stops its progress before it has converged. The SIREN generator is more sensitive to its parameters, so its learning rate stays at $5\times10^{-5}$ and only decays at the end of the run.
	
	\emph{Weight average.} With constant learning rates, the SIREN comes within about $1\%$ of HMC in $\chi_2$ after a few thousand updates. After that, the generator with the current weights, which we call the \emph{live} generator, wanders. Near the critical point, its $\chi_2$ stays between $-1.3$ and $+2.8\%$ of HMC (Fig.~\ref{fig:training6}c). At $m^2=1$, where the batches are smaller, it fluctuates between snapshots with a standard deviation of $4$ to $9\%$. The final decay of the learning rates reduces these fluctuations but does not remove them. We therefore also keep a weight average of the generator, $\bar\beta\leftarrow0.9998\,\bar\beta+0.0002\,\beta$ after each update. It does not enter training, has a memory of about $1/(1-0.9998)=5\times10^3$ updates, and starts from the initial generator. At $L=6$, we report all FNS results for the weight-averaged generators. At $L=12$, we also report the live generator at the end of training.
	
	\subsection{Evaluation}\label{sec:evaluation}
	During training, we measure the observables every $1000$ updates (every $250$ updates for the fixed probes at $m^2=1$) on $20\,000$ independent configurations, with jackknife errors over $20$ blocks. For the final evaluation, we draw $5\times10^5$ independent configurations from each final generator, which for FNS is the weight average. For the fixed probes at $m^2=1$, we use $5.12\times10^5$ configurations, with bootstrap errors over blocks of $4096$. For averages over seeds, we quote as the error the standard deviation between seeds divided by $\sqrt n$, or the statistical error if it is larger, and we give the distance to HMC in units of the combined error.
	
	\subsection{Training histories at \texorpdfstring{$L=6$}{L=6}}\label{sec:histories6}
\begin{figure}[htbp]
		\centering
		\includegraphics[width=\linewidth]{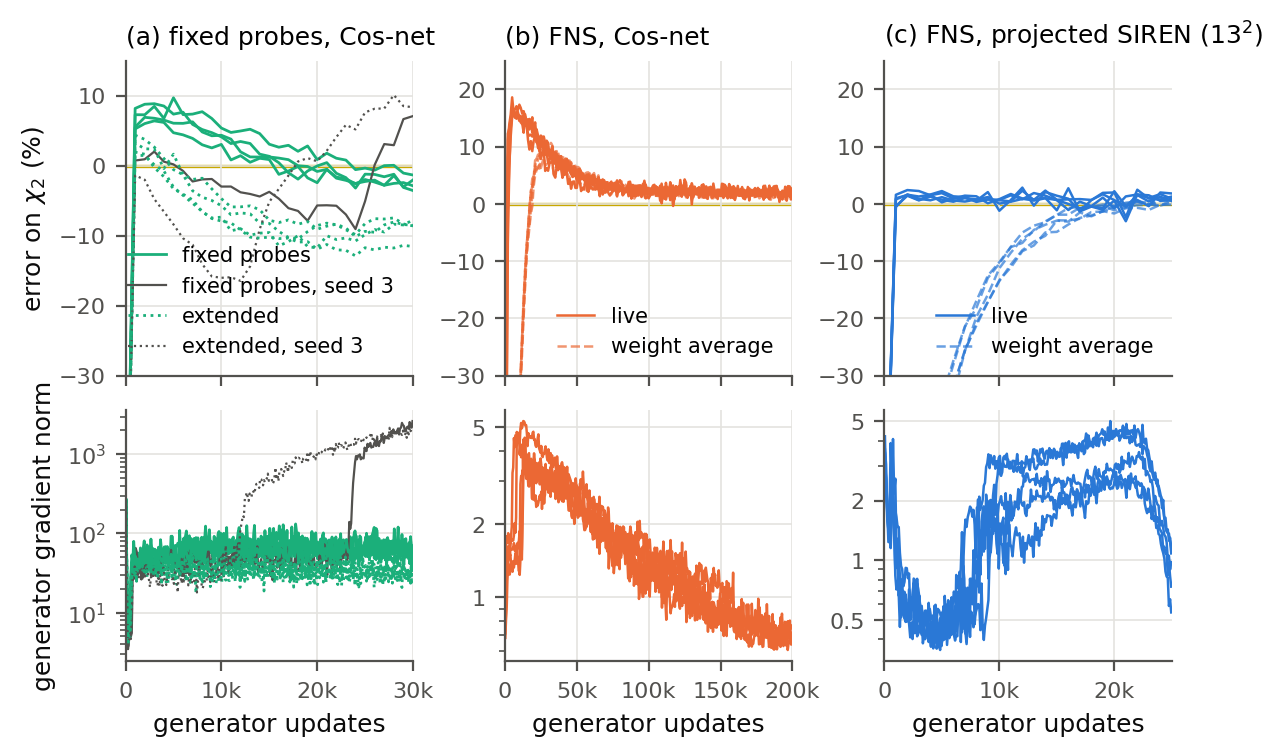}
		\caption{Training histories at $L=6$, $m^2=-1.9$. Top: relative error in $\chi_2$, measured every $10^3$ updates on $2\times10^4$ configurations. For FNS, solid lines show the live generator and dashed lines the weight average. Bottom: gradient norm of the generator, median over blocks of $100$ updates ($500$ for the Cos-net). (a) Fixed probes (solid) and extended fixed probes (dotted), five seeds each. The diverged seed $3$ of each is shown in gray. (b) FNS with the Cos-net, five seeds. (c) FNS with the projected SIREN on the $13^2$ grid, five seeds.}
		\label{fig:training6}
	\end{figure}

	Figure~\ref{fig:training6} shows the training histories near the critical point. The fixed probes overshoot early, with $\chi_2$ $6$ to $10\%$ too high after $2\times10^3$ to $5\times10^3$ updates, and then drift down to $-1$ to $-3.5\%$ at the end of the run. The extended fixed probes reach a lower maximum and drift farther, to $-8$ to $-12\%$. Two runs diverge, namely seed $3$ of each construction. In these runs, the gradient norm of the generator exceeds $10^3$ after about $2.3\times10^4$ updates for the fixed probes and $0.95\times10^4$ updates for the extended fixed probes, and it reaches $4\times10^6$ and $2\times10^6$, while it stays below $2\times10^3$ in the other seeds. Their $\chi_2$ then happens to move toward HMC.
	
	The live Cos-net generator overshoots as well, with $\chi_2$ $16$ to $19\%$ too high after $5\times10^3$ to $10^4$ updates. It then relaxes, at constant learning rates, to $+1$ to $+3\%$ after $10^5$ updates and stays there. The weight average starts from the Hartree ensemble and lags behind the live generator. It reaches its maximum of $+8$ to $+11\%$ near $3\times10^4$ updates, and after $10^5$ updates the two agree.
	
	\section{Self-diagnosis}
	\label{Ssec:diagnosis}
	\subsection{Measuring \texorpdfstring{$J$}{J} after training}\label{sec:audit}
	The value of $J$ at the end of training depends on the history of the training critic, that is, on its learning rate, $n_c$, and schedule, so it cannot be compared between runs. We therefore evaluate every final generator in the same way. We fix the generator and train new critics against it, with fresh samples at every update. We call these the \emph{diagnostic} critics. A fixed validation set of $65\,536$ configurations determines when to stop, and we report $J$ on an independent test set of $262\,144$ configurations, which is not used for any decision. For a fixed critic, this is an unbiased estimate of $J(f)\le J_{\max}$, and hence a valid lower bound. We train each diagnostic critic for $5000$ updates on batches of $4096$, with gradients clipped at $10$ and a learning rate of $10^{-3}$ that is constant for half of the run and then decays to $2\%$ with a cosine schedule. We use four diagnostic critics, namely a copy of the training critic, the critic calibrated on the Hartree ensemble (the same for all ensembles), a new critic with the architecture of the training critic and zero initial output, and a wider new critic with two hidden layers of width $512$. We call the last two the fresh and the wide critic, and we report the largest $J/J^*$ of the four.
	
	\emph{Calibration.} When we train them in the same way against the exact Hartree ensemble, for which $J_{\max}=J^*$ is known, the wide critic reaches $99.2\%$ of $J^*$ at $m^2=-1.9$ and $96.7\%$ at $m^2=1$, and the fresh critic reaches $97.7\%$ and $86.0\%$. The critic of width $512$ that we use at $L=12$ reaches $97.4\%$ of $J^*$ at that size. Note that the calibration is done at $J\sim J^*$, which is two to three orders of magnitude above the values for the FNS ensembles, and the result does not carry over to such small values. It tests whether the critic architecture is expressive enough, not whether a given diagnosis has converged.
	
	\emph{HMC as a control.} Applied to HMC configurations, for which $J_{\max}=0$, the diagnosis gives no false positive. The fresh critic gives $J=0$, since its best validation point is at update $0$, and the Hartree critic gives $-0.021(1)\,J^*$. However, there are only $3.2\times10^5$ HMC configurations, which we split into training, validation, and test sets. The critic sees each training configuration about $128$ times and learns the fluctuations of this particular sample, and the penalty then makes $J$ negative on the test set. For a generator, in contrast, we draw fresh samples at every update. This control therefore shows that the procedure does not create a spurious signal, but it does not give the noise level of the diagnosis of a generator.
	
	\subsection{Statistics of the catalog}\label{sec:catstats}
	For each identity of the catalog (Section~\ref{sec:catalog}), we estimate $R=\langle Y_h\rangle$ from $2^{22}\simeq4.2\times10^6$ draws per generator, in blocks of $16\,384$. We also compute its significance $z=R/\mathrm{err}$ and its effect size $R/\mathrm{std}(Y_h)$, that is, the residual in units of its standard deviation per configuration. Since $z\simeq e\sqrt N$ for an effect size $e$, every residual of an ensemble $q\neq p$ becomes significant at large $N$. The effect size, which does not depend on $N$, is therefore the relevant measure. As a control, we evaluate the catalog on HMC configurations. We compute the gradient of the action in double precision and check it against automatic differentiation, with a relative difference below $10^{-7}$.
	
	\subsection{Conditions for a meaningful \texorpdfstring{$J$}{J}}\label{sec:preconditions}
	The value of $J$ is only meaningful if three conditions hold, none of which requires a reference. We number them in the order of the main text. (i) The generator has full rank, $\mathrm{rank}(\partial c/\partial\epsilon)=\mathcal D$ (Section~\ref{sec:generators}). Otherwise, the generated distribution has no density, and its Fisher divergence is infinite, but a critic with finitely many parameters can still return a small $J$. (ii) The critic architecture is calibrated on the Hartree ensemble, that is, its strongest diagnostic critic reaches at least $95\%$ of $J^*$ (Section~\ref{sec:audit}). (iii) $J/J^*\simeq1$ at the start of training. A generator that starts at the Hartree ensemble has $J/J^*=1$ by definition, and a pretrained generator should be close to that.
	
	\subsection{Discarding runs}\label{sec:exclusion}
	We discard a run if the value of $J/J^*$ of its final generator is far above that of the other seeds of the same construction. This rule uses no reference, and we can apply it before any comparison with HMC.
	
	\section{Results at \texorpdfstring{$L=6$}{L=6}}
	\label{sec:results}
	
	\subsection{Diagnosis of the final generators and discarded runs}\label{sec:auditres}
	Table~\ref{tab:audit} lists $J/J^*$ for all generators at $L=6$.
	
	\begin{table}[htbp]
		\centering\small
		\begin{tabular}{lcc}
			\toprule
			& $m^2=1$ & $m^2=-1.9$\\
			\midrule
			(a) fixed probes & $24$ to $36$ & $11$ to $12$; seed $3$: $26$\\
			extended fixed probes &$62$ to $68$ & $1.7$ to $2.1$; seed $3$: $25$\\
			(b) FNS, Cos-net & $(1.7\text{ to }2.4)\times10^{-2}$ & $(1.3\text{ to }2.8)\times10^{-2}$\\
			(c) FNS, projected SIREN & $(0.5\text{ to }1.2)\times10^{-2}$; seed $0$: $12.5$ & $(1.5\text{ to }1.9)\times10^{-3}$\\
			\bottomrule
		\end{tabular}
		\caption{Diagnosis at $L=6$. We give $J/J^*$, the largest value over the four diagnostic critics, for each final generator (weight-averaged for FNS), as a range over the seeds that we keep, together with the values of the diverged seeds. $J^*=0.1146$ ($m^2=1$) and $4.149$ ($m^2=-1.9$).}
		\label{tab:audit}
	\end{table}
	
	Three runs diverged. At $m^2=1$, this happened for one of the six SIREN seeds, seed $0$. After about $8\times10^4$ of its $2\times10^5$ updates, still at constant learning rates, its generator drifted away while the $J$ of its training critic dropped to about zero, so the critic no longer followed the generator. At the end of the run, $\chi_2$ is $17\%$ too high and $U_{4,0}$ is negative. At $m^2=-1.9$, seed $3$ of both fixed-probe constructions diverged, with a gradient norm that grows rapidly after about $2.3\times10^4$ and $0.95\times10^4$ updates (Section~\ref{sec:histories6}).
	
	The diagnosis clearly identifies all three runs. At $m^2=1$, the diverged SIREN seed has $J/J^*=12.5$, while the other SIREN seeds have at most $1.2\times10^{-2}$. At $m^2=-1.9$, the two diverged runs have $26$ and $25$, compared with $11$ to $12$ and $1.7$ to $2.1$ for the other seeds of the same construction. We therefore discard them (Section~\ref{sec:exclusion}). For the SIREN at $m^2=1$, we trained a sixth seed with the same settings, so that five seeds remain. The observables of the two diverged fixed-probe runs happen to be close to HMC, with $\chi_2$ off by $+7$ and $+9\%$ and $U_{4,0}$ by $-8$ and $+1\%$. Including them would therefore have biased the means over five seeds toward HMC. Near the critical point, where the SIREN and the Cos-net use larger batches (Table~\ref{tab:protocols}), none of their ten runs diverged. Since the settings also differ in run length and schedule, we cannot attribute this difference to any one of them.
	
	The values of $J/J^*$ are lower bounds. For the five Cos-net generators at $m^2=-1.9$, almost every diagnostic critic has its best validation point at the last update. The wide critic gives about twice the value of the training critic, and it still rises by $10\%$ over its last $1000$ updates, despite the decay of the learning rate. The ratio $\mathcal S/\gamma\mathcal P$ is then $2.0$ to $2.1$, as at the optimum, so the critic has the right amplitude, but this says nothing about its shape (Section~\ref{sec:fns}). A wider critic is not always stronger either. At $m^2=1$, the wide critic, which starts from zero, reaches only $3.6\times10^{-3}\,J^*$ on a Cos-net generator in $5000$ updates, while the training critic reaches $1.7$ to $2.4\times10^{-2}\,J^*$. Hence, the diagnosis gives the ordering of the ensembles, but not the values of their Fisher divergence.
	
	All results below are for the generators that we keep. Table~\ref{tab:obsfull} collects the observables at $m^2=1$ and $m^2=-1.9$.
	
	\begin{table*}[htbp]
		\centering\footnotesize
		\resizebox{\linewidth}{!}{%
			\begin{tabular}{lcccccc}
				\toprule
				& Hartree & HMC & Fixed probes & Extended fixed probes & FNS, Cos-net & FNS, projected SIREN\\
				\midrule
				\multicolumn{7}{l}{\emph{Symmetric regime}, $m^2=1$}\\
				$\chi_2$ & $0.48522$ & $0.49996(27)$ & $0.50125(85)$ $[1.4]$ & $0.5034(28)$ $[1.2]$ & $0.50003(48)$ $[0.1]$ & $0.49964(77)$ $[0.4]$\\
				$U_{4,0}$ & $0$ & $0.01785(54)$ & $-0.00737(93)$ $[23]$ & $0.0209(28)$ $[1.1]$ & $0.01703(89)$ $[0.8]$ & $0.0149(12)$ $[2.2]$\\
				$U_4^{\rm loc}$ & $0$ & $0.05191(7)$ & $0.04714(8)$ $[45]$ & $0.05033(38)$ $[4.1]$ & $0.04995(13)$ $[13]$ & $0.05250(25)$ $[2.3]$\\
				$V^{-1}\!\int\!\langle\phi^2\rangle$ & $0.17682$ & $0.17866(5)$ & $0.17814(9)$ $[5.2]$ & $0.17857(6)$ $[1.2]$ & $0.17854(3)$ $[2.1]$ & $0.17860(3)$ $[1.0]$\\
				$J/J^*$ & $1$ & & $24$ to $36$ & $62$ to $68$ & $0.017$ to $0.024$ & $0.005$ to $0.012$\\
				\midrule
				\multicolumn{7}{l}{\emph{Near the critical point}, $m^2=-1.9$}\\
				$\chi_2$ & $3.834$ & $11.163(7)$ & $10.918(51)$ $[4.8]$ & $10.160(91)$ $[11]$ & $11.364(9)$ $[18]$ & $11.179(12)$ $[1.2]$\\
				$U_{4,0}$ & $0$ & $0.5027(2)$ & $0.3758(48)$ $[27]$ & $0.4565(79)$ $[6]$ & $0.5109(5)$ $[14]$ & $0.5039(3)$ $[3.0]$\\
				$U_4^{\rm loc}$ & $0$ & $0.3113(1)$ & $0.2842(2)$ $[103]$ & $0.2791(24)$ $[13]$ & $0.3104(2)$ $[4.5]$ & $0.3115(2)$ $[0.8]$\\
				$V^{-1}\!\int\!\langle\phi^2\rangle$ & $0.3601$ & $0.5416(1)$ & $0.5240(7)$ $[25]$ & $0.5161(19)$ $[13]$ & $0.5429(2)$ $[6]$ & $0.5408(3)$ $[2.7]$\\
				$J/J^*$ & $1$ & & $11$ to $12$ & $1.7$ to $2.1$ & $0.013$ to $0.028$ & $0.0015$ to $0.0019$\\
				\bottomrule
		\end{tabular}}
		\caption{Observables of the regulated theory ($\lambda=0.5$, $\Lambda=\pi$, $L=6$) for the generators that we keep, weight-averaged for FNS, each evaluated on $5\times10^5$ configurations. The errors are the standard deviation between seeds divided by $\sqrt n$. In the symmetric regime, there are five generators per method and two for the extended fixed probes. For the SIREN, these are the five of six seeds that we keep, and HMC has ten chains of $10^6$ trajectories. Near the critical point, there are five generators for each FNS construction and four of five for each fixed-probe construction, and HMC has $16$ chains of $2\times10^5$ trajectories. The brackets give the distance to HMC in units of the combined error. $J/J^*$: range over the generators (Section~\ref{sec:audit}).}
		\label{tab:obsfull}
	\end{table*}
	
	\subsection{Symmetric regime}\label{Ssec:symmetric}
	At $m^2=1$, the theory is almost Gaussian (upper block of Table~\ref{tab:obsfull}, and Table~\ref{tab:seeds1} for every generator). The Hartree ensemble gets $\chi_2$ right to $3\%$, but its connected fourth moments vanish. The fixed probes reproduce the shift of $\chi_2$, but they miss the non-Gaussian fluctuations in every seed, with $U_4^{\rm loc}$ $9\%$ too low and $U_{4,0}$ of the wrong sign. With learned probes, both architectures reproduce $\chi_2$ and the density to $0.1\%$. The SIREN agrees with HMC within $2.3$ standard deviations on every observable. The Cos-net misses $U_4^{\rm loc}$ by $3.8\%$, or $13$ standard deviations, and every seed is $3.2$ to $4.7\%$ too low, so the deviation is systematic. It is not due to the size of the generator, since a Cos-net generator of width $256$, with about $10^5$ parameters, still gives a $U_4^{\rm loc}$ that is $3.6\%$ too low.
	
	\begin{table}[htbp]
		\centering\small
		\begin{tabular}{lccccc}
			\toprule
			Run & $\chi_2$ & $U_{4,0}$ & $U_4^{\rm loc}$ & $V^{-1}\!\int\!\langle\phi^2\rangle$ & $J/J^*$\\
			\midrule
			HMC (10 chains) & $0.49996(27)$ & $0.01785(54)$ & $0.05191(7)$ & $0.17866(5)$ & \\
			\midrule
			fixed probes, $s=0$ & $0.49878(93)$ & $-0.00902(236)$ & $0.04725(21)$ & $0.17811(3)$ & $36$\\
			fixed probes, $s=1$ & $0.50312(93)$ & $-0.00565(232)$ & $0.04711(21)$ & $0.17820(3)$ & $27$\\
			fixed probes, $s=2$ & $0.49982(93)$ & $-0.00796(234)$ & $0.04703(21)$ & $0.17811(3)$ & $26$\\
			fixed probes, $s=3$ & $0.50167(93)$ & $-0.00473(232)$ & $0.04693(21)$ & $0.17841(3)$ & $24$\\
			fixed probes, $s=4$ & $0.50283(94)$ & $-0.00948(236)$ & $0.04740(21)$ & $0.17787(3)$ & $29$\\
			\midrule
			FNS Cos-net, $s=0$ & $0.49883(101)$ & $0.01488(246)$ & $0.05025(18)$ & $0.17855(4)$ & $0.017$\\
			FNS Cos-net, $s=1$ & $0.50125(111)$ & $0.01888(195)$ & $0.04991(22)$ & $0.17863(7)$ & $0.024$\\
			FNS Cos-net, $s=2$ & $0.49986(76)$ & $0.01506(215)$ & $0.04947(16)$ & $0.17847(4)$ & $0.021$\\
			FNS Cos-net, $s=3$ & $0.50098(115)$ & $0.01733(203)$ & $0.05010(22)$ & $0.17847(5)$ & $0.021$\\
			FNS Cos-net, $s=4$ & $0.49922(110)$ & $0.01902(231)$ & $0.05003(24)$ & $0.17857(9)$ & $0.017$\\
			\midrule
			FNS SIREN, $s=0$ (diverged) & $0.58633(112)$ & $-0.01859(276)$ & $-0.02119(31)$ & $0.20958(10)$ & $12.5$\\
			FNS SIREN, $s=1$ & $0.50221(97)$ & $0.01630(175)$ & $0.05173(22)$ & $0.17870(4)$ & $0.0052$\\
			FNS SIREN, $s=2$ & $0.49883(79)$ & $0.01174(195)$ & $0.05322(20)$ & $0.17852(5)$ & $0.0078$\\
			FNS SIREN, $s=3$ & $0.49923(104)$ & $0.01855(181)$ & $0.05274(20)$ & $0.17859(6)$ & $0.0117$\\
			FNS SIREN, $s=4$ & $0.50027(109)$ & $0.01290(185)$ & $0.05263(19)$ & $0.17863(6)$ & $0.0058$\\
			FNS SIREN, $s=5$ & $0.49767(113)$ & $0.01524(227)$ & $0.05220(24)$ & $0.17859(5)$ & $0.0114$\\
			\bottomrule
		\end{tabular}
		\caption{All generators in the symmetric regime, $m^2=1$ ($s$ denotes the seed), with the sampling errors at fixed weights. For the fixed probes, we use $5.12\times10^5$ configurations and bootstrap errors. For FNS, we use the weight-averaged generators, $5\times10^5$ configurations, and jackknife errors over $20$ blocks.}
		\label{tab:seeds1}
	\end{table}
	
\begin{figure}[htbp]
		\centering
		\includegraphics[width=0.6\linewidth]{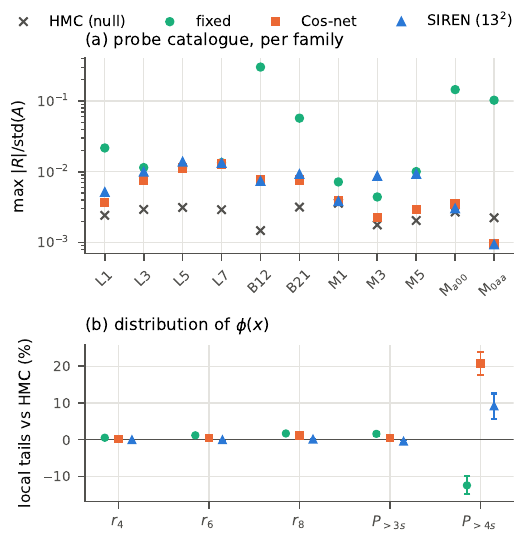}
		\caption{Self-diagnosis at $m^2=1$, without reference. (a) Largest effect size in each family of the catalog. Crosses show HMC ($10^6$ configurations), which gives the noise level. (b) Local tails relative to HMC, $r_{2n}=\langle\phi^{2n}\rangle/\langle\phi^2\rangle^n$ and $P(|\phi|>ks)$, with $s^2=\langle\phi^2\rangle$. SIREN: $13^2$ grid, seeds $1$ to $5$.}
		\label{fig:diag}
	\end{figure}

	On $10^6$ HMC configurations, the catalog gives $\mathrm{rms}\,z=1.04$ and $\max|z|=2.7$ (Table~\ref{tab:probecatalog} and Fig.~\ref{fig:diag}). The fixed probes satisfy the families that are closest to their loss, \texttt{L1}, \texttt{L3}, \texttt{M1} and \texttt{M3}, to within $6\sigma$. However, they violate the correlations between local fluctuations and the zero mode, that is, \texttt{Ma00}, \texttt{M0aa}, and \texttt{B12} at large separation, by $5$ to $13\%$, with effect sizes of $0.05$ to $0.3$. Moreover, they satisfy the identities they were trained on as well as the FNS ensembles do. Evaluated again on $2^{20}$ fresh draws with an unbiased estimate of the norm, $\|R_2\|^2$ is $6$ to $15\times10^{-4}$ per seed, compared with $8$ to $10\times10^{-4}$ for the Cos-net FNS generators, with $\mathrm{rms}\,z=1.1$ to $1.2$ for both and $1.0$ for HMC. The failure of the fixed probes at $m^2=1$ is therefore not a failure of the optimization. The identities that are imposed are satisfied, but those outside the loss are not. If we add the violated families to the loss (Section~\ref{sec:trainfixed}), $U_{4,0}$ is restored and the error in $U_4^{\rm loc}$ drops to $3\%$ (Table~\ref{tab:obsfull}).
	
	The Cos-net FNS generators mainly violate the identities with high local powers, \texttt{L5} and \texttt{L7}, by up to $51\sigma$. These test the distribution of $\phi(x)$ at a single point, which is consistent with the deficit in $U_4^{\rm loc}$. Indeed, the tails of this distribution are about $20\%$ too heavy beyond four standard deviations (Fig.~\ref{fig:diag}b). The effect size is about $10^{-2}$ per configuration, or $0.6\sigma$ per batch of $4096$, which may be why the training critic does not remove it. The SIREN generators violate the catalog less, with $\mathrm{rms}\,z=5.2$. Their largest effects, $0.009$ to $0.014$, are in the local families at the short separation $r=(0,2)$ and in the highest momentum shells of \texttt{M3} and \texttt{M5}. They therefore concern correlations at the scale of the cutoff rather than the distribution of $\phi$ at a single point. For the SIREN (seeds $1$ to $5$), the local moments $r_4$ to $r_8$ and the tail probabilities $P(|\phi|>2s)$ and $P(|\phi|>3s)$ agree with HMC within $0.5\%$, while $P(|\phi|>4s)$ is $9\%$ too large, which is $2.8$ standard deviations.
	
	\begin{table}[htbp]
		\centering\small
		\begin{tabular}{lcccccccc}
			\toprule
			& \multicolumn{4}{c}{max $|z|$ in family} & \multicolumn{4}{c}{max effect size}\\
			\cmidrule(lr){2-5}\cmidrule(lr){6-9}
			family & HMC & fixed probes & Cos-net & SIREN & HMC & fixed probes & Cos-net & SIREN\\
			\midrule
			\texttt{L1} & $1.5$ & $4.4$ & $8.5$ & $10.7$ & $0.0024$ & $0.0217$ & $0.0037$ & $0.0051$\\
			\texttt{L3} & $1.7$ & $6.0$ & $23.5$ & $10.2$ & $0.0029$ & $0.0115$ & $0.0076$ & $0.0099$\\
			\texttt{L5} & $2.1$ & $13.6$ & $51.0$ & $9.5$ & $0.0031$ & $0.0114$ & $0.0113$ & $0.0138$\\
			\texttt{L7} & $2.4$ & $23.5$ & $40.7$ & $8.2$ & $0.0029$ & $0.0135$ & $0.0129$ & $0.0133$\\
			\texttt{B12} & $1.2$ & $68.6$ & $21.4$ & $16.6$ & $0.0015$ & $0.3027$ & $0.0076$ & $0.0074$\\
			\texttt{B21} & $2.5$ & $85.8$ & $23.3$ & $10.0$ & $0.0032$ & $0.0574$ & $0.0076$ & $0.0092$\\
			\texttt{M1} & $1.5$ & $6.4$ & $9.4$ & $7.9$ & $0.0036$ & $0.0072$ & $0.0039$ & $0.0038$\\
			\texttt{M3} & $1.9$ & $4.3$ & $8.0$ & $13.6$ & $0.0018$ & $0.0044$ & $0.0023$ & $0.0087$\\
			\texttt{M5} & $2.5$ & $12.0$ & $8.8$ & $14.4$ & $0.0020$ & $0.0101$ & $0.0029$ & $0.0093$\\
			\texttt{Ma00} & $2.7$ & $96.4$ & $5.9$ & $6.4$ & $0.0027$ & $0.1454$ & $0.0035$ & $0.0030$\\
			\texttt{M0aa} & $2.4$ & $95.9$ & $4.2$ & $2.1$ & $0.0022$ & $0.1030$ & $0.0010$ & $0.0009$\\
			\bottomrule
		\end{tabular}
		\caption{Catalog at $m^2=1$, with five generators per method (weight-averaged for FNS, seeds $1$ to $5$ for the SIREN), about $10^6$ draws per generator, and $10^6$ HMC configurations. Over the $216$ identities, HMC gives $\mathrm{rms}\,z=1.04$, the fixed probes $30.1$, the Cos-net FNS generators $12.2$, and the SIREN generators $5.2$. For the eight most violated identities of each method, the residual has the same sign in all five seeds.}
		\label{tab:probecatalog}
	\end{table}
	
	\subsection{Near the critical point}\label{sec:criticalres}
	At $m^2=-1.9$ (lower block of Table~\ref{tab:obsfull}, and Table~\ref{tab:seedscrit} for every generator), the fixed probes miss the double well. Their distribution of $m$ has a flat top and is cut off near $|m|\simeq0.85$, and $U_{4,0}$ is $25\%$ too low. The extended fixed probes produce a double well, but with too shallow a valley, so $U_{4,0}$ improves to $-9\%$ while $\chi_2$ gets worse, from $-2\%$ to $-9\%$. The Cos-net reproduces the double well and gets $U_4^{\rm loc}$ right to $0.3\%$. However, its distribution of $m$ is slightly too bimodal, with a deficit of about $0.04$ in the density at $m=0$ and an excess at the peaks. As a result, its $\chi_2$ and $U_{4,0}$ are $1.8\%$ and $1.6\%$ too high, by nearly the same amount in all five seeds. This deviation is again systematic, and the training history shows that it is a plateau, reached after about $10^5$ updates (Fig.~\ref{fig:training6}b). The SIREN reproduces the four observables to within $0.06$ to $0.24\%$, with deviations of $+0.14\%$ in $\chi_2$, $+0.24\%$ in $U_{4,0}$, $+0.06\%$ in $U_4^{\rm loc}$, and $-0.14\%$ in the density. Two observables lie about $3\sigma$ from HMC, so the agreement is at the level of a few tenths of a percent rather than within errors. These numbers are for the weight-averaged generators. The live SIREN generators at the end of training deviate by $0.2$ to $0.7\%$ on the four observables when averaged over the five seeds, and a single seed deviates by up to $1.2\%$ in $\chi_2$ (Fig.~\ref{fig:training6}c).
	
	\begin{table}[htbp]
		\centering\small
		\begin{tabular}{lccccc}
			\toprule
			Run & $\chi_2$ & $U_{4,0}$ & $U_4^{\rm loc}$ & $V^{-1}\!\int\!\langle\phi^2\rangle$ & $J/J^*$\\
			\midrule
			HMC ($16$ chains) & $11.163(7)$ & $0.5027(2)$ & $0.3113(1)$ & $0.5416(1)$ & \\
			\midrule
			fixed probes, $s=0$ & $10.844(8)$ & $0.3699(5)$ & $0.2841(2)$ & $0.5226(2)$ & $11.4$\\
			fixed probes, $s=1$ & $10.883(12)$ & $0.3713(5)$ & $0.2848(3)$ & $0.5240(2)$ & $11.9$\\
			fixed probes, $s=2$ & $11.067(16)$ & $0.3901(6)$ & $0.2844(4)$ & $0.5258(3)$ & $11.8$\\
			fixed probes, $s=3$ (diverged) & $11.931(8)$ & $0.4639(20)$ & $0.3055(7)$ & $0.5470(2)$ & $26.2$\\
			fixed probes, $s=4$ & $10.878(16)$ & $0.3717(6)$ & $0.2837(4)$ & $0.5236(3)$ & $10.9$\\
			\midrule
			extended, $s=0$ & $10.221(7)$ & $0.4616(3)$ & $0.2805(1)$ & $0.5172(2)$ & $2.05$\\
			extended, $s=1$ & $10.290(8)$ & $0.4699(4)$ & $0.2840(2)$ & $0.5197(2)$ & $1.74$\\
			extended, $s=2$ & $10.239(11)$ & $0.4611(5)$ & $0.2793(2)$ & $0.5170(3)$ & $2.14$\\
			extended, $s=3$ (diverged) & $12.126(7)$ & $0.5061(22)$ & $0.3107(9)$ & $0.5472(2)$ & $25.2$\\
			extended, $s=4$ & $9.890(13)$ & $0.4335(4)$ & $0.2725(3)$ & $0.5106(3)$ & $1.97$\\
			\midrule
			FNS Cos-net, $s=0$ & $11.391(9)$ & $0.5128(3)$ & $0.3107(2)$ & $0.5433(2)$ & $0.028$\\
			FNS Cos-net, $s=1$ & $11.350(9)$ & $0.5103(3)$ & $0.3104(2)$ & $0.5428(2)$ & $0.014$\\
			FNS Cos-net, $s=2$ & $11.345(12)$ & $0.5101(3)$ & $0.3099(2)$ & $0.5425(3)$ & $0.015$\\
			FNS Cos-net, $s=3$ & $11.355(14)$ & $0.5100(4)$ & $0.3104(2)$ & $0.5426(3)$ & $0.014$\\
			FNS Cos-net, $s=4$ & $11.377(14)$ & $0.5111(4)$ & $0.3108(3)$ & $0.5432(3)$ & $0.013$\\
			\midrule
			FNS SIREN, $s=0$ & $11.191(11)$ & $0.5033(4)$ & $0.3113(2)$ & $0.5412(2)$ & $0.0018$\\
			FNS SIREN, $s=1$ & $11.218(12)$ & $0.5052(3)$ & $0.3121(2)$ & $0.5416(3)$ & $0.0019$\\
			FNS SIREN, $s=2$ & $11.163(12)$ & $0.5039(3)$ & $0.3112(2)$ & $0.5404(3)$ & $0.0015$\\
			FNS SIREN, $s=3$ & $11.174(10)$ & $0.5036(4)$ & $0.3117(2)$ & $0.5407(2)$ & $0.0016$\\
			FNS SIREN, $s=4$ & $11.151(10)$ & $0.5035(3)$ & $0.3110(2)$ & $0.5403(2)$ & $0.0017$\\
			\bottomrule
		\end{tabular}
		\caption{All generators near the critical point, $m^2=-1.9$ and $L=6$, with $5\times10^5$ configurations each. For FNS, we use the weight-averaged generators, and for the fixed probes the final ones. The errors are sampling errors at fixed weights. $J/J^*$: largest value over the four diagnostic critics (Section~\ref{sec:audit}).}
		\label{tab:seedscrit}
	\end{table}
	
	\subsection{What \texorpdfstring{$J$}{J} orders}\label{sec:auditorder}
	
	At both $m^2=1$ and $m^2=-1.9$, $J/J^*$ (Table~\ref{tab:audit}) orders the fixed probes, the Cos-net, and the SIREN in the same way as the comparison with HMC does (Table~\ref{tab:obsfull}). However, $J$ orders the ensembles by their distance to the target, not by the error in a given observable, and the extended fixed probes illustrate this in both directions. At $m^2=1$, they restore $U_{4,0}$ and are closer to HMC than the fixed probes on all four observables, yet their $J$ is about twice as large, $62$ and $68$ compared with $24$ to $36$. For seed $0$, most of the excess comes from the zero mode and the first momentum shell, although the marginal distributions of these modes and the correlation between their squares are closer to HMC than for the fixed probes. This suggests that the added probes correct these moments by deforming the joint shape of the density, which the score detects but the moments do not. Near the critical point, the situation is reversed. Their $J$ is about six times smaller than that of the fixed probes, but their error in $\chi_2$ is larger, $-9\%$ compared with $-2\%$. For both fixed-probe constructions and at both values of $m^2$, the final generator is farther from the target than the Hartree ensemble it starts from. Within one construction, $J$ does not order the seeds by their error either. For the five Cos-net generators, the rank correlation between $J$ and the error in $\chi_2$ lies between $-0.4$ and $0.3$.
	
	Near the critical point, HMC ($3.2\times10^5$ configurations from $32$ chains) passes the catalog, with $\mathrm{rms}\,z=0.79$, $\max|z|=3.1$, a single identity above $|z|=3$, and an effect size of $0.0014$. With $2^{22}$ draws, the catalog shows significant violations for the SIREN generators, with $\mathrm{rms}\,z\simeq15$, although they are accurate to $0.25\%$. The reason is that their effect size of $0.007$ to $0.009$ per configuration is significant at this sample size. At a single point, their moments $r_4$ to $r_8$ agree with HMC within $0.2\%$ and $P(|\phi|>2s)$ is $1.7\%$ too low, while $P(|\phi|>3s)$ is $76\%$ too large. However, this is a very rare event, with a probability of $3\times10^{-6}$ per site in HMC. The Cos-net generators again violate mostly the local identities with $\phi^5$ and $\phi^7$, with an effect size of about $0.013$.
	
	\subsection{Separating the architecture from the generator}\label{sec:control}
	The Cos-net and the SIREN differ both in the architecture, that is, the map $\omega\mapsto c$, and in the head of the generator, that is, the map $\epsilon\mapsto\omega$. To separate the two, we use a control generator. It keeps the trunk of the SIREN generator, but its head outputs the $49$ coefficients directly, $c=b+\mathrm{head}(\mathrm{trunk}(\epsilon))$, without a SIREN, a projection, or a multiplicative Gaussian path. Since the parameters of the Cos-net are the $c_a$ themselves, this is the Cos-net architecture with the generator of the SIREN. The control and the SIREN have the same generator but different architectures, so comparing them isolates the effect of the SIREN. We train all control runs at $m^2=-1.9$ and $L=6$ with the SIREN settings of Table~\ref{tab:protocols}, and we use two widths,
	\begin{center}\small
		\begin{tabular}{lll}
			\toprule
			generator & count & parameters\\
			\midrule
			SIREN (trunk, head $\to369$ weights, $369$ base weights) & $3200+4160+23\,985+369$ & $31\,714$\\
			control, width $64$ & $3200+4160+3185+49$ & $10\,594$\\
			control, width $135$ & $6750+18\,360+6664+49$ & $31\,823$\\
			\bottomrule
		\end{tabular}
	\end{center}
	
	After pretraining on the Hartree ensemble like the SIREN (Section~\ref{sec:generators}), the controls end far from HMC, with $\chi_2=6.59(35)$ at width $64$ and $9.336(6)$ at width $135$, compared with $11.163(7)$. Condition (iii) of Section~\ref{sec:preconditions} reveals this without a reference. After pretraining, their moments and their energy distance and sliced Wasserstein distance to the Hartree ensemble are at the level of the sampling noise, yet the diagnosis gives $J/J^*=40$ to $120$ at step $0$, compared with $0.7$ to $0.8$ for the SIREN after the same pretraining. Both distances used in pretraining test one-dimensional projections and global moments. The Fisher divergence instead compares scores, that is, the local shape of the density. This shape can be wrong, for instance through local oscillations or a concentration near a submanifold, even if every tested projection is right.
	
	To give the control a fair chance, we also started it exactly at the Hartree ensemble, with an additional direct path, $c=e^{\log s}\epsilon+b+\mathrm{head}(\mathrm{trunk}(\epsilon))$. Here, the head starts at zero and $\log s$ at the Hartree widths, so $J/J^*=1.00$ at step $0$, and the learning rate of the generator increases linearly during a warm-up phase. We compared four settings at width $135$, namely a pretrained start with a learning rate of $5\times10^{-5}$ for the generator, and starts at the Hartree ensemble with $5\times10^{-5}$, $1.5\times10^{-5}$, and $5\times10^{-6}$. We chose the setting with the smallest $J$, without reference to HMC, and ran it at both widths with two seeds. It ends at $J/J^*=0.03$ to $0.09$, which is $17$ to $57$ times the SIREN value, with $\chi_2$ and $U_{4,0}$ $8$ to $10\%$ too high and local moments $1$ to $3\%$ off. In the catalog, the pretrained and tuned controls have effect sizes of $0.036$ to $0.14$, and their pattern is closer to that of the Cos-net, with correlations of $+0.5$ to $+0.8$, than to that of the SIREN.
	
	We conclude that the advantage of the SIREN comes from the SIREN itself. We do not know the mechanism, but it is not a better conditioning of the optimization. The pullback metric with respect to the trainable parameters, $(\partial c/\partial\beta)^\top(\partial c/\partial\beta)$, has condition numbers of $110$ to $240$ and an effective rank of $23$ to $28$ out of $49$ for the SIREN, compared with $18$ to $51$ and $41$ to $43$ for the control. Hence, a parameter step of the SIREN generator moves fewer directions of $c$, yet the SIREN trains better. Since Adam rescales the step of each parameter separately, the spectrum of this metric is less decisive, but this does not reverse the comparison.
	
	\section{A larger box near the critical point: \texorpdfstring{$L=12$}{L=12}}
	\label{sec:L12}
	
	\subsection{Setup}\label{sec:L12setup}
	We take $L=12$ and $N=6$, which gives $\mathcal D=169$ at the same cutoff $\Lambda=\pi$, with $m^2=-1.9$ and $\lambda=0.5$. We evaluate the projected SIREN on the $25^2$ quadrature grid and train it with the settings of $L=6$ (Table~\ref{tab:protocols}). The batches have $65\,536$ configurations for both networks, accumulated over $4\times16\,384$ on an A100 and $16\times4096$ on a GB10. The learning rate of the generator is $5\times10^{-5}$, with a cosine decay that starts after $2\times10^4$ of the $2.5\times10^4$ updates, the learning rate of the critic is $3\times10^{-3}$, and the weight average has a decay factor of $0.9998$. A run with $n_c=5$ takes about $6.6$\,h on an A100, and a run with $n_c=15$ about $52$\,h on an NVIDIA GB10. The HMC reference, with $32$ chains of $5\times10^5$ trajectories, gives $\chi_2=34.134(17)$, $U_{4,0}=0.51890(16)$, $U_4^{\rm loc}=0.316143(50)$, and a density of $0.530649(55)$. We use an independent run of $32$ chains with $10^5$ trajectories each as the control for the catalog and for the bin weights below. At this size, the critic must be wider, as the fraction of the exact $J^*$ that it reaches against the Hartree ensemble shows (condition (ii) of Section~\ref{sec:preconditions}),
	\begin{center}\small
		\begin{tabular}{lcccc}
			\toprule
			& $J^*$ & width $128$ & width $256$ & width $512$\\
			\midrule
			$L=6$ & $4.15$ & $0.986$ & & \\
			$L=8$ & $6.70$ & $0.95$ & & \\
			$L=12$ & $14.61$ & $0.83$ (saturates) & $0.945$ & $0.974$\\
			\bottomrule
		\end{tabular}
	\end{center}
	For the $L=12$ runs and their diagnosis, we use the critic of width $512$.
	
	\subsection{Two failures}\label{sec:L12failures}
\begin{figure}[htbp]
		\centering
		\includegraphics[width=\linewidth]{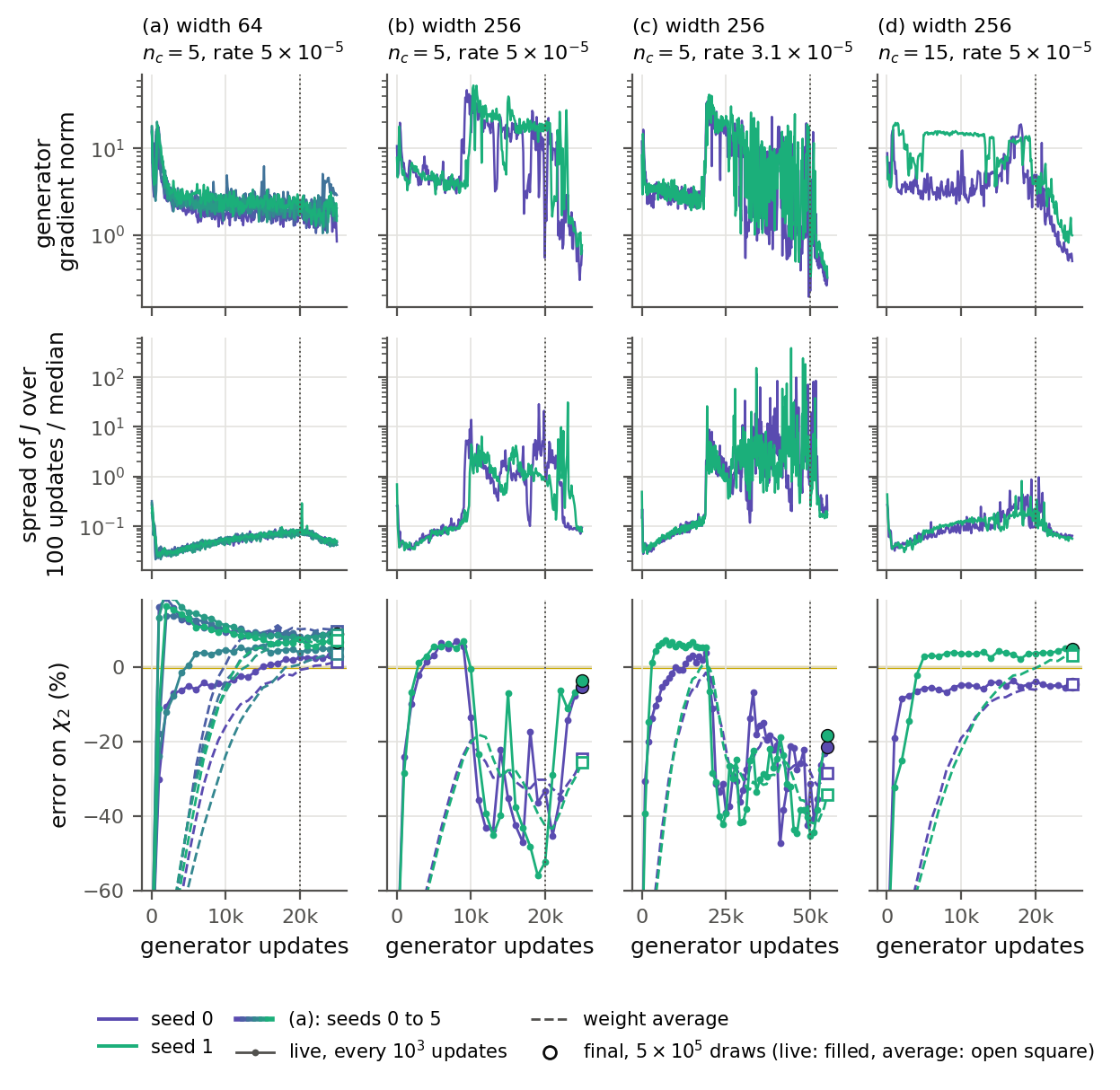}
		\caption{Training histories at $L=12$, $m^2=-1.9$. (a) Generator width $64$, six seeds, colored from purple (seed $0$) to green (seed $5$), with $2.5\times10^4$ updates. (b) to (d) Width $256$, two seeds each, with seed $0$ in purple and seed $1$ in green. (b) $n_c=5$ with the learning rate of $L=6$ and $2.5\times10^4$ updates. (c) $n_c=5$ with a learning rate of $3.1\times10^{-5}$ and $5.5\times10^4$ updates. (d) $n_c=15$, otherwise as in (b). Top: gradient norm of the generator, median over blocks of $100$ updates. Middle: standard deviation of the training objective $J$ over blocks of $100$ updates, divided by its median, which measures the amplitude of the cycle. Bottom: relative error in $\chi_2$ of the live generator, measured every $10^3$ updates on $2\times10^4$ configurations (dots), and of the weight average (dashed), which starts from the pretrained generator. The symbols at the end show the final evaluation on $5\times10^5$ configurations, filled for the live generator and open for the weight average. Dotted vertical lines mark the start of the decay of the learning rates.}
		\label{fig:training12}
	\end{figure}

	\emph{Width $64$: rank deficiency.} For the first runs, we used the generator trunk of $L=6$, whose width $64$ is smaller than $\mathcal D$. Every draw then passes through a layer of width $64$, so $\mathrm{rank}(\partial c/\partial\epsilon)\le64$, and the rank computed in double precision is $62$ to $64$. The generated distribution therefore lives on a submanifold of dimension at most $64$ in the $169$-dimensional regulated space. It has no density, its Fisher divergence is infinite, and it cannot represent the target. The six seeds end $1.4$ to $9.8\%$ too high in $\chi_2$, and $+6.5\%$ on average. Their training histories show no limit cycle (Fig.~\ref{fig:training12}a). After about $1.5\times10^4$ updates, the live $\chi_2$ of four seeds settles between $+6$ and $+9\%$, and seed $3$ stays near $+5\%$. Seed $0$, which starts below HMC, is still rising at the end of the run, from $-5\%$ after $5\times10^3$ updates to $+3\%$. The diagnosis, which gives a lower bound limited by the critic architecture, finds $J/J^*=2.3$ to $2.8\times10^{-3}$, as small as at $L=6$. Condition (i) is meant to catch exactly this failure.
	
	\emph{Width $256$: limit cycle.} With width $256$, the rank is full, but training with $n_c=5$ becomes unstable (Fig.~\ref{fig:training12}b and c). At some point, the gradient norm of the generator jumps by about a factor of ten and then stays two to five times above its earlier level. At the same time, the training objective starts to oscillate from one update to the next, with a period of about ten updates. Its standard deviation over $100$ updates grows from $0.05$ to $0.12$ of its median to $0.5$ to $10$ times the median. The critic and the generator have entered a limit cycle. With the learning rate of $L=6$, this happens after about $9.5\times10^3$ updates. We reduced the learning rate of the generator to $3.1\times10^{-5}$, by the ratio of the field displacement per parameter step at the two widths, and trained for $55\,000$ updates with a decay that starts at $5\times10^4$. This delays the onset to about $1.85\times10^4$ updates. In both cases, the onset happens at about the same update in the two seeds, when the product of the learning rate and the number of updates is about $0.5$. Since Adam changes each parameter by about the learning rate per update, this product bounds the distance from the pretrained generator. Lowering the learning rate thus only delays the onset, which suggests that the instability is caused by a region of parameter space rather than by the step size. We also ruled out aliasing on the quadrature grid as a cause. The aliased fraction does not change at the onset, and a seed with $2.5$ times more aliasing became unstable at the same update.
	
	Before the onset, the live generators are already a few percent off, with $\chi_2$ between $-8$ and $+7\%$. During the cycle, their $\chi_2$ jumps between $-56$ and $+5\%$. The oscillation dies out during the final decay of the learning rates, and the live generator relaxes toward HMC. The weight-averaged generators average over the cycle and underestimate $\chi_2$ by $25$ to $34\%$. The instability is visible without a reference, namely in the gradient norm, in the oscillation of the training objective, and in the diagnosis of the weight averages, which gives $J/J^*=5.4\times10^{-3}$ to $1.4\times10^{-2}$, two to five times the values at width $64$.
	
	\subsection{Live generators and fifteen critic updates}\label{sec:L12live}
	The weight average has a memory of about $5\times10^3$ updates and starts from the pretrained generator. For roughly the first $1.5\times10^4$ updates, it therefore still reflects this starting point, as the dashed lines in Fig.~\ref{fig:training12} show. For this reason, we also evaluate the live generator at $L=12$.
	
	During the cycle, the live $\chi_2$, measured every $10^3$ updates on $2\times10^4$ configurations, varies between $-47$ and $-6\%$ (median $-35\%$) and between $-56$ and $-0.4\%$ (median $-29\%$) for the two seeds with a learning rate of $5\times10^{-5}$, and between $-47$ and $+4\%$ (median $-26\%$) and between $-45$ and $+5\%$ (median $-30\%$) with $3.1\times10^{-5}$. Since the period is about ten updates, snapshots that are $10^3$ updates apart see essentially random phases of the cycle, so these ranges underestimate its amplitude. In all four runs, the cycle dies out once the learning rates decay. The fast oscillation drops from $100$ to $250\%$ of the mean to $1$ to $8\%$ over the last $10^3$ updates, and the live generator relaxes toward HMC (Table~\ref{tab:nc5live}). The runs with the lower learning rate move less during the decay and are still relaxing when training stops. Note that with this single pair of settings, we cannot separate the effect of the learning rate from that of the run length. The $-25$ to $-34\%$ of the weight averages (Table~\ref{tab:L12full}) is thus the average over the cycle, not the state of the generator at the end of training. The large $J$ of the weight averages has the same origin. The live generators give $J/J^*=7.5$ and $7.0\times10^{-4}$ with a learning rate of $5\times10^{-5}$, and $1.30$ and $0.89\times10^{-3}$ with $3.1\times10^{-5}$. These values are at or below the level of $L=6$, $1.5$ to $1.9\times10^{-3}$, even for the generators that are $18$ and $21\%$ off. At width $64$, the value of $J/J^*$ for the live generators, $2.1$ to $2.4\times10^{-3}$, is about $10\%$ below that of the weight averages.
	
	\begin{table}[htbp]
		\centering\small
		\begin{tabular}{l|c|c|c|c}
			\toprule
			learning rate, updates & seed & live $\chi_2$ from the start of the decay to the end & final live & final weight average\\
			\midrule
			$5\times10^{-5}$, $25\,000$ & $0$ & $-33$, $-45$, $-35$, $-14$, $-8$, $-6\%$ & $-5.2\%$ & $-24.6\%$\\
			& $1$ & $-52$, $-29$, $-6$, $-11$, $-7$, $-4\%$ & $-3.6\%$ & $-25.6\%$\\
			$3.1\times10^{-5}$, $55\,000$ & $0$ & $-31$, $-41$, $-35$, $-26$, $-23$, $-21\%$ & $-21.4\%$ & $-28.4\%$\\
			& $1$ & $-45$, $-44$, $-38$, $-27$, $-21$, $-18\%$ & $-18.2\%$ & $-34.2\%$\\
			\bottomrule
		\end{tabular}
		\caption{Width $256$ with $n_c=5$. Relative error in $\chi_2$ of the live generator during the final decay of the learning rates, from snapshots on $2\times10^4$ configurations, and final values on $5\times10^5$ configurations.}
		\label{tab:nc5live}
	\end{table}
	
	If the cycle is caused by a critic that lags behind the generator, more critic updates per generator update should remove it. We therefore trained two seeds with $n_c=15$, with otherwise the same settings as the runs with a learning rate of $5\times10^{-5}$ (Fig.~\ref{fig:training12}d). Neither run enters a cycle. The standard deviation of the objective stays between $0.04$ and $0.25$ of its median, apart from a few short spikes up to about the median near $2\times10^4$ updates, which do not affect $\chi_2$. The gradient norm of seed $1$ stays three to four times that of seed $0$ up to $1.2\times10^4$ updates, again without any oscillation of the objective. The live $\chi_2$ reaches a plateau after about $5\times10^3$ updates, near $-5\%$ for seed $0$ and at $+3$ to $+4\%$ for seed $1$, which moves to $+4.8\%$ during the decay. At the end, the weight average of seed $1$ has not yet caught up with its live generator (Table~\ref{tab:nc15}).
	The diagnosis gives $J/J^*=1.2$ to $1.7\times10^{-3}$, at the level of the accurate SIREN ensembles at $L=6$, and the fresh critics alone find only $5\times10^{-5}$ to $3\times10^{-4}$.
	
	\begin{table}[htbp]
		\centering\small
		\begin{tabular}{lccccc}
			\toprule
			& HMC & \multicolumn{2}{c}{seed $0$} & \multicolumn{2}{c}{seed $1$}\\
			& & weight average & live & weight average & live\\
			\midrule
			$\chi_2$ & $34.134(17)$ & $32.58(3)$ $[-4.5\%]$ & $32.56(3)$ $[-4.6\%]$ & $35.19(4)$ $[+3.1\%]$ & $35.78(3)$ $[+4.8\%]$\\
			$U_{4,0}$ & $0.51890(16)$ & $0.4980(3)$ $[-4.0\%]$ & $0.4975(3)$ $[-4.1\%]$ & $0.5292(4)$ $[+2.0\%]$ & $0.5337(3)$ $[+2.9\%]$\\
			$U_4^{\rm loc}$ & $0.316143(50)$ & $0.31303(11)$ $[-1.0\%]$ & $0.31205(10)$ $[-1.3\%]$ & $0.31998(9)$ $[+1.2\%]$ & $0.31983(12)$ $[+1.2\%]$\\
			$V^{-1}\!\int\!\langle\phi^2\rangle$ & $0.530649(55)$ & $0.52567(13)$ $[-0.9\%]$ & $0.52537(14)$ $[-1.0\%]$ & $0.53275(17)$ $[+0.4\%]$ & $0.53538(18)$ $[+0.9\%]$\\
			$P_0$ & $0.25$ & $0.286$ & $0.287$ & $0.229$ & $0.221$\\
			$J/J^*$ & & $1.39\times10^{-3}$ & $1.24\times10^{-3}$ & $1.65\times10^{-3}$ & $1.49\times10^{-3}$\\
			$J/J^*$, fresh critic & & $1.1\times10^{-4}$ & $5.5\times10^{-5}$ & $3.0\times10^{-4}$ & $1.0\times10^{-4}$\\
			catalog rms effect & $0.0018$ & $0.013$ & $0.0051$ & $0.027$ & $0.0065$\\
			$A$ & $12.7$ & $17.3$ & $17.2$ & $10.2$ & $9.6$\\
			\bottomrule
		\end{tabular}
		\caption{Width $256$ with $n_c=15$ at $L=12$, $m^2=-1.9$. Weight-averaged and live generators of both seeds, with $5\times10^5$ configurations each. The errors are sampling errors at fixed weights, and the brackets give the deviation from HMC. $J/J^*$: largest value over the four diagnostic critics, and value of the fresh critic alone (Section~\ref{sec:audit}).}
		\label{tab:nc15}
	\end{table}
	
	\subsection{Conditional distributions and bin weights}\label{sec:L12bins}
	We write $\phi=c_0/\sqrt V+\phi_\perp$, where $\phi_\perp$ is the field without its zero mode. At fixed $c_\perp$, the action is a quartic polynomial in $c_0$, so the conditional distribution $p(c_0\,|\,c_\perp)$ is a known one-dimensional density that can be sampled exactly. Replacing the generated $c_0$ by an exact sample from it is a Gibbs step, which leaves $p$ invariant and cannot increase the Kullback--Leibler divergence to $p$. At width $64$, this step changes $\chi_2$ by at most $1.3\%$, so the error in $\chi_2$ does not come from this conditional distribution. Still, the conditional distribution of the generators is not exact. The identity \texttt{M0aa}, $\langle c_a^2\,c_0\,\partial S/\partial c_0\rangle=\langle c_a^2\rangle$, which tests it, is violated in four of the six seeds at width $64$, with $|z|=31$ to $99$, and in all four runs at width $256$ with $n_c=5$.
	
	If we sort the configurations into bins of $|c_0|$ given by the quartiles of HMC, we find that the conditional distribution of the other modes is nearly right as well, since $\langle\phi_\perp^2\rangle$ in each bin is within $-1.9$ to $+2.9\%$ of HMC. Let $P_b$ be the weight of bin $b$ and $y_b=\langle\phi_\perp^2\,|\,b\rangle$. The error then splits as
	\begin{equation}
		\Delta\langle\phi_\perp^2\rangle=\sum_b(P_b^q-P_b^p)\,y_b^p+\sum_bP_b^q\,(y_b^q-y_b^p),
	\end{equation}
	where the first sum is the error due to wrong weights with the right conditional widths, and the second is the error due to wrong conditional widths with the right weights. The total error, $-1$ to $-4\%$ at width $64$ and $+9$ to $+13\%$ at width $256$ with $n_c=5$, comes mainly from the weights, which contribute $-0.4$ to $-3.5\%$ and $+8.7$ to $+12.4\%$, while the conditional part is $-1.1$ to $+0.7\%$. In HMC, $y_b=0.394$, $0.317$, $0.258$, and $0.206$ from the center outward, so the field without its zero mode fluctuates more near $m=0$. We denote by $P_0$ the weight of the central bin, which contains the quarter of HMC configurations with the smallest $|m|$, $|m|<0.32$. It is $0.19$ to $0.25$ at width $64$, which is therefore too bimodal, $0.39$ to $0.46$ for the weight averages at width $256$ with $n_c=5$, and $0.29$ and $0.23$ with $n_c=15$.
	
	The same split applies to $\chi_2=V\langle m^2\rangle$, with $\langle m^2\rangle_b$ in place of $y_b$. For the two live generators with $n_c=15$, it attributes $-4.3$ and $+4.4\%$ to the bin weights and $-0.3$ and $+0.4\%$ to the conditional part. Hence, their errors, which have opposite signs, also come from the weights, with $P_0=0.287$ and $0.221$.
	
	\subsection{Amplification factor}\label{sec:L12A}
	If we expand $\lambda(c_0/\sqrt V+\phi_\perp)^4$, the cross term $6\lambda\,c_0^2\phi_\perp^2/V$ adds to the mass term of the zero mode, while the term linear in $\phi_\perp$ integrates to zero. In the mean-field approximation, where we replace $\int\phi_\perp^2$ by $V\langle\phi_\perp^2\rangle$, the quadratic coefficient of the zero mode becomes
	\begin{equation}
		\kappa_0=\tfrac12m^2+6\lambda\langle\phi_\perp^2\rangle ,
	\end{equation}
	which is $-0.95+0.69=-0.26$ at $L=6$ and $-0.95+0.88=-0.07$ at $L=12$. The fluctuations of the nonzero modes thus act as a positive mass for the zero mode, which partly cancels the negative $m^2$ that creates the double well. A relative error $\delta$ in $\langle\phi_\perp^2\rangle$ changes $\kappa_0$ by a relative amount $A\delta$, with
	\begin{equation}
		A=\frac{6\lambda\langle\phi_\perp^2\rangle}{|\kappa_0|}=\frac{6\lambda\langle\phi_\perp^2\rangle}{\big|\frac12m^2+6\lambda\langle\phi_\perp^2\rangle\big|} .
		\label{Seq:A}
	\end{equation}
	We compute $A$ for each generator from its own $\chi_2$ and density, using $\langle\phi_\perp^2\rangle=V^{-1}\!\int\!\langle\phi^2\rangle-\chi_2/V$, so no reference is needed. We find
	\begin{center}\small
		\begin{tabular}{lcc}
			\toprule
			ensembles & $A$ (generators) & $A$ (HMC)\\
			\midrule
			$L=6$, $m^2=1$ & $0.50$ & $0.50$\\
			$L=6$, $m^2=-1.9$ & $2.67$ to $2.68$ & $2.72$\\
			$L=12$, width $64$ & $7.9$ to $11.1$ & $12.7$\\
			$L=12$, width $256$, $n_c=5$, before the onset & $9.1$ to $11.4$ & \\
			$L=12$, width $256$, $n_c=5$, final & $21$ to $104$ ($\kappa_0>0$) & \\
			$L=12$, width $256$, $n_c=15$ & $17.3$, $10.2$ (live $17.2$, $9.6$) & \\
			\bottomrule
		\end{tabular}
	\end{center}
	Since $A$ is computed from the generator, an error of the generator also affects $A$. The seeds at width $64$ with the largest errors in $\chi_2$ give the smallest $A$, since their $\langle\phi_\perp^2\rangle$ is too small. As a check against HMC, in nine of the twelve final ensembles at $L=12$, and in the four stable phases before the onset at width $256$, the relative error in $\chi_2$ is $-2.0$ to $-2.9$ times that in $\langle\phi_\perp^2\rangle$, for errors of both signs between $-4\%$ and $+13\%$. The other three ensembles give $-1.3$ and $-1.5$ for the two smallest errors, and $-1.7$ for the weight average of seed $1$ with $n_c=15$, which lags behind its live generator ($-2.1$ for the live generator). At $L=6$, $\langle\phi_\perp^2\rangle$ is $0.5$ to $0.7\%$ too low in all five SIREN seeds, while $\chi_2$ is off by $0.0$ to $0.6\%$, so the factor is below one. A one-dimensional mean-field model of $c_0$ alone does not predict this factor quantitatively, so $A$ only indicates the amplification and cannot be used to correct the error.
	
	\subsection{Mixing proportions and the tilt}\label{sec:L12tilt}
	
	Divergences based on the score cannot detect wrong mixing proportions if the modes are well separated~\cite{Wenliang:2020bls}, because the weight of a mode then enters $\log q$ as a constant on its support, which drops out of the gradient. This is not the case here. At $L=12$, the density of $m$ drops only by a factor of $3.6$ between the peaks and $m=0$, and the reweighting below costs as much in the Kullback--Leibler divergence as in the Fisher divergence.
	
	If $p(c_0\,|\,c_\perp)$ is exact, the ratio $q/p$ depends only on $c_\perp$. The observed bin weights then correspond to a reweighting, or tilt, along $\Phi=\int\phi_\perp^2=\sum_{a\neq0}c_a^2$. We reweighted the $3.2\times10^5$ HMC configurations at $L=12$ by $w\propto e^{\alpha\Phi}$, with $\alpha$ fitted to the central weight $P_0$ alone, and the effective sample size is at least $0.64$ of the draws. In whitened coordinates, $s_q-s_p=2\alpha\,\sigma_ac_a$ for $a\neq0$, so $J_{\max}=\alpha^2\langle\sum_{a\neq0}\sigma_a^2c_a^2\rangle_q$, which we normalize by $J^*=14.61$. We find
	\begin{center}\small
		\begin{tabular}{lccccccccc}
			\toprule
			$P_0$ & $0.19$ & $0.20$ & $0.21$ & $0.221$ & $0.25$ & $0.287$ & $0.39$ & $0.42$ & $0.46$\\
			\midrule
			$\alpha$ & $-0.018$ & $-0.015$ & $-0.012$ & $-0.0084$ & $0$ & $+0.0099$ & $+0.034$ & $+0.041$ & $+0.050$\\
			$\chi_2$ (reweighted HMC) & $+12.1\%$ & $+10.0\%$ & $+7.9\%$ & $+5.7\%$ & $0$ & $-6.8\%$ & $-23.8\%$ & $-28.3\%$ & $-34.1\%$\\
			$J_{\max}/J^*$ & $7.3\times10^{-4}$ & $5.0\times10^{-4}$ & $3.2\times10^{-4}$ & $1.6\times10^{-4}$ & $0$ & $2.6\times10^{-4}$ & $3.6\times10^{-3}$ & $5.4\times10^{-3}$ & $8.4\times10^{-3}$\\
			\bottomrule
		\end{tabular}
	\end{center}
	The tilt fitted to $P_0$ alone reproduces the errors in $\chi_2$. Seed by seed (Table~\ref{tab:L12seeds}), the four seeds at width $64$ that are most off, with $P_0=0.194$ to $0.203$, give $+9.3$ to $+11.3\%$, while we observe $+7.3$ to $+9.8\%$, and the tilt costs $J_{\max}/J^*=4.4$ to $6.4\times10^{-4}$. Seeds $3$ and $0$, with $P_0=0.225$ and $0.247$, give $+4.8$ and $+0.5\%$ compared with the observed $+3.6$ and $+1.4\%$, at a cost of $1.2\times10^{-4}$ and about $10^{-6}$. For the weight averages at width $256$ with $n_c=5$, whose $P_0$ also reflects the average over the cycle, the tilt gives $-23$ to $-34\%$, compared with the observed $-25$ to $-34\%$. For all six seeds at width $64$, the cost of the tilt is below the value of $J/J^*$ for the SIREN ensembles at $L=6$, $1.5$ to $1.9\times10^{-3}$. The change of the score per mode, $2\alpha c_a$, is small. However, $\Phi$ is a sum over $168$ modes and is correlated with $|c_0|$, so a small $\alpha$ moves a large weight between the center and the wells. At $L=6$, the same tilt has a much smaller effect, since $\alpha=\pm0.02$ changes $P_0$ by only $\pm0.013$ and $\chi_2$ by $\mp2.7\%$, at $J/J^*=3\times10^{-4}$. The measured values of $J/J^*$ lie above those of the tilt, as expected if the generators also have other errors. Since \texttt{M0aa} shows that $p(c_0\,|\,c_\perp)$ is not exact, the tilt only gives the cost of the wrong mixing proportions, not the total divergence.
	
	Along the tilt, the Kullback--Leibler divergence is half the Fisher divergence in whitened coordinates. The ratio $\mathrm{KL}/F$ is $0.52$ and $0.54$ for the two values of $P_0$ with $n_c=15$, where $\mathrm{KL}=7.7\times10^{-3}$ and $5.2\times10^{-3}$, and it stays near $0.5$ up to the values for width $256$, where $\mathrm{KL}\simeq0.15$ for an error of $-28\%$. This is the ratio for a shifted Gaussian in whitened coordinates, for which $\mathrm{KL}=\mu^2/2$ and $F=\mu^2$, so the Gaussian logarithmic Sobolev inequality $\mathrm{KL}\le F/2$ is saturated. If the score were blind to this direction, we would instead find $\mathrm{KL}/F\gg1/2$. The error in $\chi_2$ thus lies along a direction that is cheap in every divergence, and the costs grow as the square of the error. For the seeds at width $64$, the tilt is quantitative and predicts $+11.3\%$ for the worst seed, where we observe $+9.8\%$. For the seeds with $n_c=15$, it overshoots, with $-6.8$ and $+5.7\%$ compared with $-4.6$ and $+4.8\%$ for the live generators. Here, it only gives the sign and the order of magnitude, because their bin weights are not those of a pure tilt. For seed $0$, for instance, the weight of the outermost bin is $P_3=0.237$, while the tilt gives $0.216$. The values of $J/J^*$ of these generators are $5$ and $10$ times the cost of the tilt. At that level, the pull along the tilt is small compared with the other residuals of the generator, and where a seed ends up along this direction depends on the run. This is why the two seeds with $n_c=15$ end on opposite sides of HMC. Their error is not due to an unfinished relaxation. Instead, each seed ends at a different position along a direction that costs little in any divergence.
	
	To compare the cost of the tilt for the same error at both sizes, we choose $\alpha$ at each size such that the reweighted $\chi_2$ lies $5\%$ below or above HMC. For this, we use $3.2\times10^5$ HMC configurations from $32$ chains per size at $m^2=-1.9$. We compute jackknife errors by leaving out one chain at a time and refitting $\alpha$ in each replicate, and the effective sample size is above $0.987$ of the draws. The linear response, $\dd\log\chi_2/\dd\alpha|_{\alpha=0}=\mathrm{Cov}_p(c_0^2,\Phi)/\chi_2$, is $-1.3424(43)$ at $L=6$ and $-6.816(15)$ at $L=12$. We find
	\begin{center}\small
		\begin{tabular}{ccrccc}
			\toprule
			$L$ & $\Delta\chi_2/\chi_2$ & $\alpha$ & $\mathrm{KL}(q_\alpha\Vert p)$ & $F_z(q_\alpha\Vert p)$ & $J_{\max}/J^*$\\
			\midrule
			$6$ & $-5\%$ & $0.03654$ & $0.006069(26)$ & $0.017656(97)$ & $1.06\times10^{-3}$\\
			$6$ & $+5\%$ & $-0.03805$ & $0.005834(25)$ & $0.01706(10)$ & $1.03\times10^{-3}$\\
			$12$ & $-5\%$ & $0.007273$ & $0.004177(10)$ & $0.008000(33)$ & $1.37\times10^{-4}$\\
			$12$ & $+5\%$ & $-0.007415$ & $0.004080(10)$ & $0.007544(30)$ & $1.29\times10^{-4}$\\
			\bottomrule
		\end{tabular}
	\end{center}
	Here, $J_{\max}=F_z/4\gamma$ with $\gamma=1$, normalized by $J^*=4.149$ and $14.61$. For the same error in $\chi_2$, the tilt costs about $30\%$ less in the Kullback--Leibler divergence at $L=12$ than at $L=6$, and about eight times less in $J/J^*$. At both sizes, a $5\%$ error along this direction costs less than the value of $J/J^*$ for the accurate SIREN ensembles at $L=6$. Hence, $J$ does not bound such an error at either size, and the accuracy at $L=6$ is only established by the comparison with HMC.
	
	\subsection{Catalog}\label{sec:L12catalog}
	At this size, the catalog has $679$ identities from the same $11$ families, constructed as at $L=6$. Each \texttt{L} or \texttt{B} family has $91$ identities at $L=12$, compared with $28$ at $L=6$. The independent HMC run ($\chi_2=34.128(39)$) passes the catalog, with $\mathrm{rms}\,z=1.01$ and one identity above $|z|=3$, where about two are expected. We evaluate each generator, both the weight average and the live generator, on $2^{22}$ draws.
	\begin{center}\small
		\begin{tabular}{lccc}
			\toprule
			ensembles & identities & weight averages & live generators\\
			\midrule
			$L=6$, SIREN ($5$ seeds) & $216$ & $0.007$ to $0.009$ & $0.004$ to $0.014$\\
			$L=12$, width $64$ ($6$) & $679$ & $0.016$ to $0.046$ & $0.007$ to $0.009$\\
			$L=12$, width $256$, $n_c=5$, $25\,000$ updates ($2$) & $679$ & $0.036$, $0.047$ & $0.0098$, $0.0065$\\
			$L=12$, width $256$, $n_c=5$, $55\,000$ updates ($2$) & $679$ & $0.034$, $0.041$ & $0.029$, $0.023$\\
			$L=12$, width $256$, $n_c=15$ ($2$) & $679$ & $0.013$, $0.027$ & $0.0051$, $0.0065$\\
			$L=12$, HMC, independent run & $679$ & \multicolumn{2}{c}{$0.0018$}\\
			\bottomrule
		\end{tabular}
	\end{center}
	\emph{Weight averages.} The live generators have about the same errors in $\chi_2$ as their weight averages, $+2.8$ to $+8.9\%$ compared with $+1.4$ to $+9.8\%$ at width $64$, and $-4.6$ and $+4.8\%$ compared with $-4.5$ and $+3.1\%$ with $n_c=15$. However, their effect sizes are two to seven times smaller. The larger values for the weight averages come from local identities at $r=(0,0)$ and $(0,1)$, which the live generators satisfy. Averaging the weights of a SIREN generator does not give the average of the ensembles, and at $L=12$ the generator moves more during the $5\times10^3$ updates over which the average extends. At $L=6$, the average makes no difference for the catalog.
	
	\emph{Detection.} The catalog detects the two live generators with $n_c=5$ that are $18$ and $21\%$ off, with rms effects of $0.023$ and $0.029$, about three times the level at $L=6$. They mostly violate \texttt{B12} and \texttt{B21} at large separations, for instance $r=(4,11)$ and $(5,11)$, as well as \texttt{M3} and \texttt{M5}. In contrast, $J$ misses them (Section~\ref{sec:L12live}). Live generators that are a few percent off give $0.005$ to $0.010$, which is no more than for the accurate generators at $L=6$, and family by family their effects lie within the ranges at $L=6$. For \texttt{M1}, for instance, they give $0.0067$ to $0.0091$ at $L=12$, compared with $0.0081$ to $0.0093$ for the weight averages and $0.0057$ to $0.0109$ for the live generators at $L=6$. No live generator has an error between $9$ and $18\%$, so the detection threshold of the catalog lies somewhere in this range.
	
	\emph{Localization.} For $7$ of the $10$ live generators that are a few percent off, the largest residual is \texttt{M1} in the lowest nonzero momentum shells, $k^2=0.55$ or $1.10$. These shells do not contain the zero mode itself. Rather, they are where a shift of the mass of $\phi_\perp$, caused by the wrong weights of the zero mode, changes the propagator most. At $L=6$, the largest residual of a live generator is \texttt{B12} at $r=(2,2)$ for two seeds, \texttt{L1} at $r=(4,4)$ for two seeds, and \texttt{M3} in the shell $k^2=10.97$ for one seed. For the weight averages of the seeds at width $64$, the violations that are common to all seeds lie in the shells $k^2=0.27$ and $0.55$, about $-3\%$ relative to the two-point function, with smaller ones of about $-0.8\%$ in the highest shells.
	
	\subsection{Summary of the \texorpdfstring{$L=12$}{L=12} runs}\label{sec:L12summary}
	Table~\ref{tab:L12full} collects the observables for the runs with $n_c=5$, and Table~\ref{tab:L12seeds} lists every generator at $L=12$, as shown in the summary figure of the main text.
	
	\begin{table*}[htbp]
		\centering\footnotesize
		\begin{tabular}{lcccc}
			\toprule
			& HMC & width $64$, 6 seeds & width $256$, 2 seeds & width $256$, 2 seeds\\
			learning rate, updates, $n_c$ & & $5\times10^{-5}$, $25\,000$, $5$ & $5\times10^{-5}$, $25\,000$, $5$ & $3.1\times10^{-5}$, $55\,000$, $5$\\
			\midrule
			$\chi_2$ & $34.134(17)$ & $36.35(46)$ $[+6.5\%]$ & $25.57(18)$ $[-25.1\%]$ & $23.5(1.0)$ $[-31.3\%]$\\
			\quad live & & $+2.8$ to $+8.9\%$ & $-5.2$, $-3.6\%$ & $-21.4$, $-18.2\%$\\
			$U_{4,0}$ & $0.51890(16)$ & $0.5392(44)$ $[+3.9\%]$ & $0.4394(19)$ $[-15.3\%]$ & $0.408(12)$ $[-21.3\%]$\\
			$U_4^{\rm loc}$ & $0.316143(50)$ & $0.3233(12)$ $[+2.3\%]$ & $0.2918(6)$ $[-7.7\%]$ & $0.2857(36)$ $[-9.6\%]$\\
			$V^{-1}\!\int\!\langle\phi^2\rangle$ & $0.530649(55)$ & $0.5367(17)$ $[+1.1\%]$ & $0.4973(13)$ $[-6.3\%]$ & $0.4921(37)$ $[-7.3\%]$\\
			$P_0$ & $0.25$ & $0.19$ to $0.25$ & $0.39$, $0.39$ & $0.42$, $0.46$\\
			$\mathrm{rank}(\partial c/\partial\epsilon)$ & & $62$ to $64$ & $169$ & $169$\\
			$J/J^*$ & & $2.3$ to $2.8\times10^{-3}$ & $5.4\times10^{-3}$, $1.4\times10^{-2}$ & $7.6\times10^{-3}$, $1.1\times10^{-2}$\\
			\quad live & & $2.1$ to $2.4\times10^{-3}$ & $7.5$, $7.0\times10^{-4}$ & $1.30$, $0.89\times10^{-3}$\\
			catalog rms effect & $0.0018$ & $0.016$ to $0.046$ & $0.036$, $0.047$ & $0.034$, $0.041$\\
			\quad live & & $0.007$ to $0.009$ & $0.0098$, $0.0065$ & $0.029$, $0.023$\\
			$A$ & $12.7$ & $7.9$ to $11.1$ & $103$, $104$ & $35$, $21$\\
			\bottomrule
		\end{tabular}
		\caption{Projected SIREN on the $25^2$ grid at $L=12$ and $m^2=-1.9$ ($\mathcal D=169$, $\Lambda=\pi$). We show the weight-averaged generators, and in the rows labeled ``live'' the generators at the end of training, with $5\times10^5$ configurations each. The errors are the standard deviation between seeds divided by $\sqrt n$, and the brackets give the deviation from HMC. Both settings at width $256$ became unstable during training. The runs with $n_c=15$ are in Table~\ref{tab:nc15}. $P_0$ is the weight of the quarter of HMC configurations with the smallest $|m|$, and $A$ is given by~\eqref{Seq:A}, computed from the generator's own $\chi_2$ and density.}
		\label{tab:L12full}
	\end{table*}
	
	\begin{table*}[htbp]
		\centering\footnotesize
		\begin{tabular}{llcccccccc}
			\toprule
			& & \multicolumn{2}{c}{error on $\chi_2$} & & \multicolumn{2}{c}{$10^3\,J/J^*$} & \multicolumn{2}{c}{catalog rms effect} & \\
			\cmidrule(lr){3-4}\cmidrule(lr){6-7}\cmidrule(lr){8-9}
			run & seed & average & live & $P_0$ (average) & average & live & average & live & $A$ (average)\\
			\midrule
			width $64$ & $0$ & $+1.4\%$ & $+2.8\%$ & $0.247$ & $2.54$ & $2.30$ & $0.028$ & $0.0073$ & $11.1$\\
			& $1$ & $+9.8\%$ & $+8.9\%$ & $0.194$ & $2.30$ & $2.12$ & $0.023$ & $0.0079$ & $7.9$\\
			& $2$ & $+8.3\%$ & $+8.9\%$ & $0.198$ & $2.56$ & $2.37$ & $0.032$ & $0.0092$ & $8.1$\\
			& $3$ & $+3.6\%$ & $+5.1\%$ & $0.225$ & $2.44$ & $2.19$ & $0.046$ & $0.0068$ & $9.5$\\
			& $4$ & $+8.7\%$ & $+8.9\%$ & $0.195$ & $2.83$ & $2.44$ & $0.041$ & $0.0085$ & $7.9$\\
			& $5$ & $+7.3\%$ & $+6.7\%$ & $0.203$ & $2.32$ & $2.11$ & $0.016$ & $0.0069$ & $8.7$\\
			\midrule
			width $256$, $n_c=5$, $5\times10^{-5}$ & $0$ & $-24.6\%$ & $-5.2\%$ & $0.386$ & $5.40$ & $0.75$ & $0.036$ & $0.0098$ & $103$\\
			& $1$ & $-25.6\%$ & $-3.6\%$ & $0.392$ & $14.3$ & $0.70$ & $0.047$ & $0.0065$ & $104$\\
			width $256$, $n_c=5$, $3.1\times10^{-5}$ & $0$ & $-28.4\%$ & $-21.4\%$ & $0.418$ & $7.57$ & $1.30$ & $0.034$ & $0.029$ & $35$\\
			& $1$ & $-34.2\%$ & $-18.2\%$ & $0.455$ & $11.1$ & $0.89$ & $0.041$ & $0.023$ & $21$\\
			\midrule
			width $256$, $n_c=15$ & $0$ & $-4.5\%$ & $-4.6\%$ & $0.286$ & $1.39$ & $1.24$ & $0.013$ & $0.0051$ & $17.3$\\
			& $1$ & $+3.1\%$ & $+4.8\%$ & $0.229$ & $1.65$ & $1.49$ & $0.027$ & $0.0065$ & $10.2$\\
			\bottomrule
		\end{tabular}
		\caption{All generators at $L=12$, both the weight average and the live generator at the end of training, with $5\times10^5$ configurations each for $\chi_2$ and $2^{22}$ for the catalog. $J/J^*$: largest value over the four diagnostic critics. $P_0$: weight of the central quartile of $|m|$ (Section~\ref{sec:L12bins}).}
		\label{tab:L12seeds}
	\end{table*}
	
	\subsection{The diagnostics do not give the size of the error}\label{sec:L12limits}
	With $2^{22}$ draws, the catalog also shows significant violations for the ensembles at $L=6$ near the critical point, which are accurate to $0.25\%$. The relevant measure is therefore the effect size, and to interpret it we need the runs at $L=6$ as a calibration. At width $64$, $J/J^*$ is only $1.5$ times its value at $L=6$, and it does not follow the error of each seed. The catalog does not rank the seeds by their error either. For the weight averages, the correlation between the rms effect of a seed and its error in $\chi_2$ is $-0.25$. Moreover, if we select the identity that best predicts the error on five seeds, it predicts the error of the sixth seed less accurately than the mean error of the other five. For the live generators, the effect size is only larger for the two generators that are $18$ and $21\%$ off. Below $9\%$, it is no larger than for the accurate generators at $L=6$ (Section~\ref{sec:L12catalog}).
	
	The mode identities cannot estimate the error either. If $\partial S/\partial c_a$ were linear in $c_a$, the violation of $\langle c_a\,\partial S/\partial c_a\rangle=1$ would equal the relative error of the two-point function of mode $a$. A sum over shells weighted by the variances would then estimate the error in $\langle\phi_\perp^2\rangle$ without a reference. For every ensemble at $L=12$, this estimate gives $-0.1$ to $-2.5\%$, while the actual errors are $-1$ to $-4\%$ and $+9$ to $+13\%$. The reason is that the ensembles find a wrong but self-consistent solution. A smaller zero mode lowers $\langle\phi^2\rangle$ and with it the effective mass of the nonzero modes, which therefore become wider, and conversely. As a result, the mode identities are nearly satisfied.
	
	Near the critical point at $L=12$, the diagnostics therefore miss errors of a few percent in $\chi_2$. A large factor $A$ warns in advance that such errors can occur, and the catalog shows where they are, but neither $J$ nor the catalog distinguishes these generators from the accurate ones at $L=6$. The catalog does detect errors of about $20\%$, which $J$ misses.
	
	\emph{Reweighting with $\log q$.} To correct the error exactly, one would reweight the generated configurations by $p/q$, which requires $\log q$. However, the projected SIREN generator is not injective. For the generators at width $256$ and $L=12$, both pretrained and final, the singular values of $\partial c/\partial\epsilon$ in whitened coordinates range from $10^{-5}$ to $10^2$. Along the most stretched direction, a segment of length $2$ in $\epsilon$ folds back $5$ to $8$ times in field space. The density of a single branch, $\log\mathcal N(\epsilon)-\log|\det\partial c/\partial\epsilon|$, is then not $\log q$, and the weights computed from it collapse, with an effective sample size of about $2\times10^{-3}$ of the draws. The diagnostics of the main text do not need $\log q$.
	
	\section{Cost}
	\label{sec:cost}
	At these sizes, training is more expensive than HMC. Near the critical point, the HMC reference at $L=6$ takes about $1.2$\,h on a CPU for errors of $10^{-4}$ in $U_{4,0}$, while each FNS generator takes $1.6$ to $5.5$\,h on a GPU (Table~\ref{tab:protocols}). On an RTX 4090 with batches of $65\,536$, one update takes $0.096$\,s for the Cos-net and $0.227$\,s for the SIREN on the $13^2$ grid, compared with $2.1$\,s for the SIREN on a $52^2$ grid. HMC slows down near the transition, with $\tau_{\rm int}(|m|)$ growing from $2.7$ to $17$ trajectories between $L=6$ and $16$ (Section~\ref{sec:hmcscan}), and its cost per trajectory grows with the number of modes. A comparison of how the two costs scale would require a critic whose width grows with $L$ (Section~\ref{sec:L12setup}), and we do not attempt it here.

\end{document}